\documentclass[aps,prx,reprint,amsmath,amssymb,nofootinbib,superscriptaddress,longbibliography,floatfix]{revtex4-1}
\usepackage{array}[=2016-10-06]

\usepackage[dvipsnames]{xcolor}  
\usepackage[colorlinks]{hyperref}
\usepackage{times}
\usepackage[pdftex]{graphicx}
\usepackage{dcolumn}
\usepackage{bm}
\usepackage{amsmath}
\usepackage{amsfonts}
\usepackage{indentfirst}
\usepackage{float}
\usepackage{subfigure}
\usepackage{algorithm}
\usepackage{algorithmicx}
\usepackage{algpseudocode}
\usepackage{verbatim}
\usepackage{makecell}
\usepackage{braket}
\usepackage{multirow}
\usepackage{booktabs,multirow}

\newcommand{\HFRC}[1][Hefei National Research Center for Physical Sciences at the Microscale and School of Physical Sciences, University of Science and Technology of China, Hefei 230026, China]{\affiliation{#1}}
\newcommand{\SHRC}[1][Shanghai Research Center for Quantum Science and CAS Center for Excellence in Quantum Information and Quantum Physics, University of Science and Technology of China, Shanghai 201315, China]{\affiliation{#1}}
\newcommand{\HFNL}[1][Hefei National Laboratory, University of Science and Technology of China, Hefei 230088, China]{\affiliation{#1}}

\begin{document}

\title{\textbf{Diting: Improved Correlated Matching with High Accuracy for Surface Codes}}

\author{Zhengzhong Yi}%
\thanks{These authors contributed equally to this work.}
\HFRC
\SHRC
\HFNL

\author{Xinpeng Yang}
\thanks{These authors contributed equally to this work.}
\HFRC
\SHRC
\HFNL

\author{Shijia Zhang}
\HFRC
\SHRC
\HFNL

\author{Yuwei Ma}
\HFRC
\SHRC
\HFNL


\author{Fusheng Chen}
\email{cfskaka@ustc.edu.cn}
\HFRC
\SHRC
\HFNL

\begin{abstract}
Correlated matching improves on minimum-weight perfect matching by using a matching in an $X$-graph to reweight the corresponding $Z$ graph, thereby exploiting correlations between $X$- and $Z$-type errors. Its accuracy is limited by two approximations: reweighting is conditioned on a single matching obtained from the source graph, and the decoder compares the probabilities of individual error configurations rather than the probabilities of logical classes. While ensemble-based matching decoders such as Harmony and Libra mitigate these limitations, they rely on stochastically perturbing the original detector error model or the corresponding original matching graph to generate diversity and require empirical tuning of multiple hyperparameters. Here we introduce Diting, a high-accuracy correlated matching decoder for surface codes that generates candidates deterministically without stochastically perturbing the original detector error model or the corresponding original matching graph. Compared with Libra, with the matching synthesis and SPC logical-class aggregation settings held fixed, Diting relies on a single hyperparameter --- the candidate depth --- whose value is straightforward to determine thanks to the deterministic candidate-generation procedure. Benchmarks on Zuchongzhi 3.2 and Willow experimental data show that Diting achieves substantially lower logical error rates than original correlated matching at every tested code distance, including a reduction of approximately $20\%$ in the mean per-cycle logical error rate at $d=7$. Diting also outperforms Tesseract at all tested distances on both datasets and generally surpasses Libra in its “degen” mode on Zuchongzhi 3.2 ($d=5,7$) and Willow (all tested distances), with its relative advantage over both decoders tending to increase with code distance. Diting further achieves a larger noise-suppression factor $\Lambda$ than all three decoders on both datasets. 
\end{abstract}

\maketitle

\section{Introduction}
\label{intro}

Quantum error correction (QEC) is essential for scaling noisy quantum processors toward fault-tolerant universal quantum computation. In stabilizer QEC, repeated stabilizer measurements reveal syndrome changes caused by physical errors. A decoder uses the observed syndrome to determine a recovery or Pauli-frame update, either by selecting a representative error configuration or by inferring the most likely logical equivalence class, thereby preserving the encoded logical information. QEC decoders must combine high decoding accuracy with computational efficiency: accurate decoding is needed both to suppress logical failures and to faithfully characterize device-level logical performance, while computational efficiency is required to handle decoding problems with large spacetime volumes.

The minimum-weight perfect matching (MWPM) decoder is among the most widely used decoders in QEC\cite{krinner2022realizing,google2023suppressing,he_experimental_2025,lin2026surface,skoric2023parallel,wu2023fusion,wu2025micro,sivak2024optimization,putterman2025hardware,bluvstein2024logical} because it reduces decoding to a weighted-graph problem that can be solved using mature and efficient algorithms. Standard MWPM typically relies on a graphlike approximation to the detector error model (DEM), which can be represented as a hypergraph\cite{higgott2025sparse,higgott2023improved}. For surface codes, this approximation decomposes the DEM according to detector type into an $X$ and a $Z$ graph. In this setting, the graph labels refer to detector type rather than error type: the $X$ ($Z$) graph is formed from $X$-type ($Z$-type) detectors that are sensitive to $Z$-type ($X$-type) error components. Standard MWPM decodes these two graphs independently. This decomposition neglects correlations between them: a single physical fault can give rise to correlated $X$- and $Z$-type error components and trigger detection events in both graphs. Consequently, matchings that are individually optimal on the two graphs need not yield the most likely joint error configuration in the original DEM.

Correlated matching partially addresses this limitation while preserving much of the computational efficiency of MWPM. It decomposes the DEM into $X$- and $Z$-type matching graphs (hereafter referred to simply as the $X$ and $Z$ graphs), obtains an initial matching on one of them (the source graph), uses that matching to reweight the other (the target graph), and then obtains a second matching on the reweighted target graph. This conditional reweighting incorporates correlations from the original DEM into the second matching step. Compared with decoding the two matching graphs independently, correlated matching uses some of the correlation information neglected by standard MWPM and has been shown to substantially improve decoding accuracy in practice\cite{fowler2013optimal,he_experimental_2025,shutty2026efficient,bausch2024learning}.

Nevertheless, correlated matching has two structural limitations. First, its treatment of correlated errors is inherently heuristic. Standard correlated matching updates the target-graph edge weights by conditioning on a single matching obtained from the source graph, without accounting for uncertainty in that matching. If the source-graph matching is incorrect, this overconfident conditioning may cause the decoder to select an incorrect logical class. Second, correlated matching performs approximate most-likely-error decoding: its final decision is based on a single error configuration rather than the aggregate probability of each logical class. It therefore does not perform maximum-likelihood decoding over logical classes.

\begin{figure*}[htb]
    \centering
    \includegraphics[width=1\linewidth]{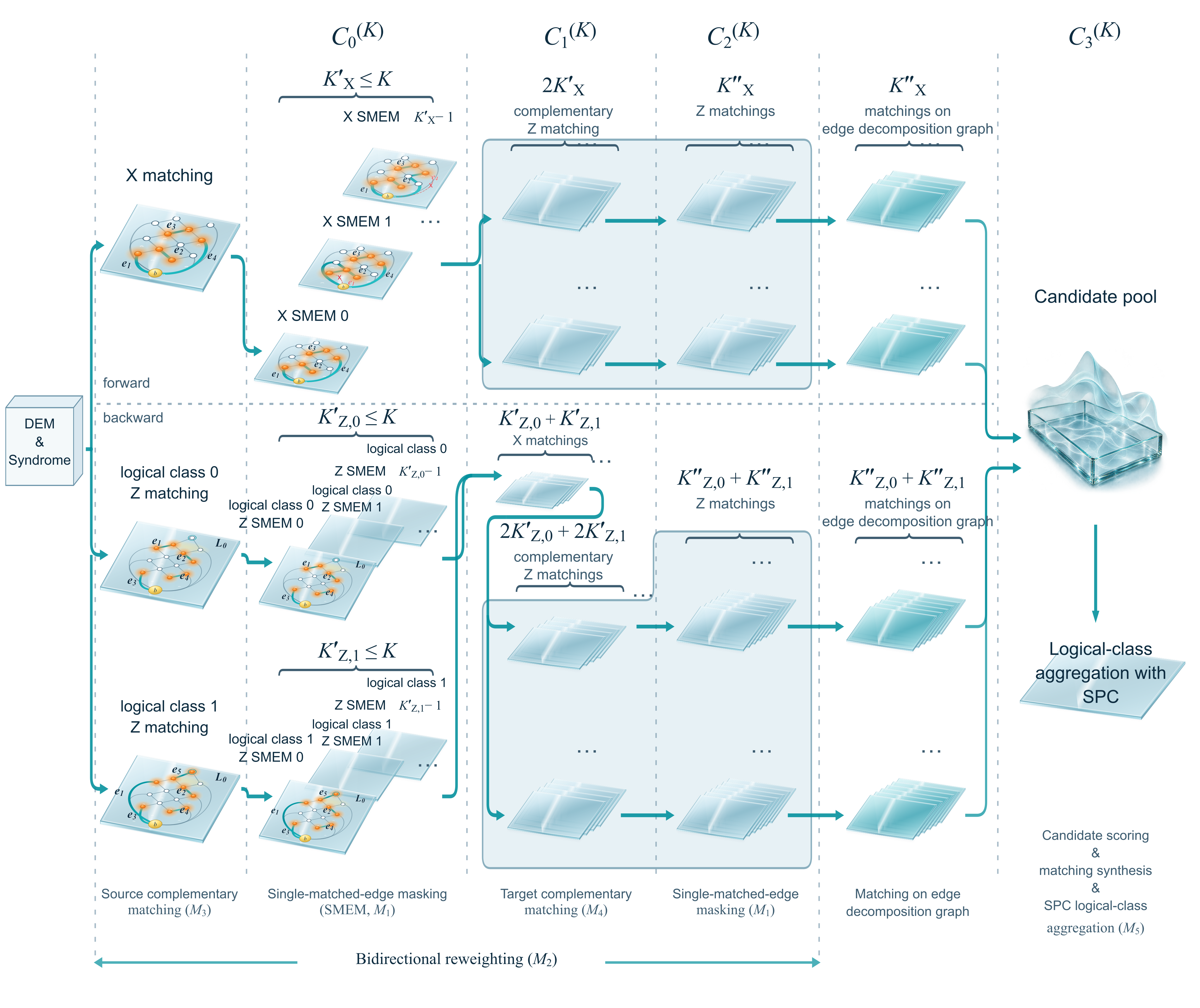}
    \caption{The overall architecture of Diting. Decoding of surface-code experiments in the $Z$ basis is used as an example.}
    \label{fig:diting_overview}
\end{figure*}

Recent ensemble-based decoders partially mitigate these limitations. Harmony\cite{shutty2026efficient} constructs an ensemble of correlated MWPM decoders, each instantiated with a perturbed prior in the matching graph, and combines their predictions through vote pooling or likelihood-based pooling. This approach improves decoding accuracy. Libra\cite{jones2024improved} extends this strategy through complementary matching\cite{hutter2014efficient,gidney2025yoked,bombin2024fault,smith2024mitigating} and matching synthesis, which combine favorable local components from different ensemble solutions; its ``degen'' variant additionally estimates the probabilities of logical classes through small positive cycles (SPCs) and has been used as a high-accuracy baseline for evaluating the neural-network decoder AlphaQubit~2~\cite{senior2025scalable}. Together, these results suggest that some of the accuracy lost by correlated matching can be recovered by generating and evaluating multiple plausible error configurations. 

In both Harmony and Libra, ensemble diversity is generated by stochastically perturbing the original DEM or the corresponding original matching graph. In this work, we propose Diting, a correlated matching decoder designed to improve decoding accuracy without relying on perturbed DEMs. Diting generates candidate matchings from the initial matching on the source graph deterministically through single-matched-edge masking without stochastically perturbing the original DEM or the corresponding original matching graph. Here, a ``\textit{\textbf{matched edge}}'' is an edge selected by MWPM on the matching graph, where two matched detectors are connected by a ``\textit{\textbf{path}}'' that may consist of multiple matched edges. We use the parameter candidate depth $K$ to bound the number of distinct candidate matchings retained for each initial source-graph matching. The actual number of retained candidates may be smaller than $K$ because each initial matching permits only finitely many single-edge masking trials, and distinct trials may return identical matchings. The precise bound is given in Sec.~\ref{sec:single-matched-edge_masking}. 

Unlike the $K$-MWM approach~\cite{lin2025approximate}, which enumerates matchings in nondecreasing weight order through successive expansions of a decoding tree, Diting generates candidates by independently masking individual edges of the same initial matching. Each masking trial requires a single call to the matching solver, and distinct solutions are retained without enforcing a global weight ordering. This avoids the tree-expansion and priority-queue selection overhead associated with ranked enumeration. Furthermore, once the initial matching is available, all masking trials can be executed in parallel, with no trial waiting for candidates generated by other trials.

With the synthesis and SPC settings held fixed, the candidate depth $K$ is the only parameter tuned in our benchmarks and can be readily determined. We select $K$ empirically using the saturation scans in Sec.~\ref{sec:benchmark_m1_m5} and Sec.~\ref{sec:benchmark-final-accuracy}. Encouragingly, these scans show only modest variation in the saturation depth $K_{\mathrm{sat}}$ with the number of QEC cycles $r$, while the Zuchongzhi 3.2 and Willow datasets yield the same saturation depths at each tested code distance.
These observations suggest that $K$ can be calibrated
on representative data and reused across batches
with similar circuit structures and noise conditions,
reducing the need for repeated calibration. In contrast, Libra relies on multiple key parameters, such as the ensemble size and the perturbation parameter $\sigma_1$ and $\sigma_2$. For $\sigma_1$ and $\sigma_2$ in particular, there currently appears to be a lack of theoretical guidance for its optimization, leaving it largely dependent on empirical trials.

Diting also addresses the overconfidence introduced by one-way reweighting. Standard correlated matching uses a single forward reweighting chain. In a $Z$-basis memory experiment, the $Z$ graph, which detects $X$-type error components, carries the relevant logical observable. The conventional reweighting direction is therefore $X \rightarrow Z$: the $X$ graph serves as the source graph, and its matching is used to reweight the $Z$ target graph. In addition to this forward chain, Diting constructs a backward $Z \rightarrow X \rightarrow Z$ chain. It first obtains a matching on the $Z$ source graph and uses it to reweight the $X$ graph. The matching obtained on the reweighted $X$ graph is then used to reweight the $Z$ graph. Candidates generated through the forward and backward chains are added to the same candidate pool for subsequent logical-class aggregation. By incorporating candidates obtained from both reweighting directions, Diting reduces its reliance on any single reweighting direction and further lowers the risk that overconfident reweighting leads to an incorrect logical-class decision.

This bidirectional reweighting differs from the iterative correlated matching~\cite{he_experimental_2025,tian2025enhancing}. These methods update the current estimates along a single alternating sequence of reweighting and matching steps, with a prescribed iteration count or a convergence-based stopping rule. In Diting, the backward chain starts from a $Z$-graph source matching obtained without prior conditioning on an $X$-graph matching. It therefore explores a different conditioning history from that of the forward chain. Diting retains candidates from both source initializations for joint logical-class evaluation, rather than relying on the final estimates from a single iterative trajectory.

To broaden the coverage of candidate error configurations across logical classes, Diting applies complementary matching to the target graph and, when the source graph carries logical observables, to the source graph as well. All the candidates are added to the candidate pool after being mapped, through matching on the \emph{\textbf{edge decomposition graph}}\cite{shutty2026efficient} (referred to as \emph{\textbf{recovery matching}}), back to error configurations on the hypergraph of the original DEM and deduplicated, and the probabilities of the resulting logical classes are estimated using matching synthesis and SPC logical-class aggregation.

Section~\ref{sec:benchmark-final-accuracy} evaluates Diting using experimental data for rotated surface codes from Zuchongzhi 3.2 and Willow. These benchmarks show substantial reductions in logical error rates (LERs) relative to original correlated matching. Diting also yields lower LERs than Tesseract\cite{aghababaie2025tesseract,grbic2026accelerating} at all tested code distances. Moreover, Diting generally yields lower LERs than our implementation of Libra in ``degen'' mode at $d=5$ and $d=7$ on Zuchongzhi 3.2 and at all tested code distances on Willow. The relative LER reduction increases with $d$ on both datasets.

The time complexity analysis in Sec.~\ref{sec:scalability} shows that, under fully parallel candidate or ensemble execution and for a fixed candidate depth $K$, a fixed number $L$ of logical observables, and a fixed Libra ensemble size $R$, Diting and Libra share the same leading matching-cost dependence on $d$ and $r$, namely $O(rN_{\mathrm r}^{\alpha}+V)$, where $r$ is the number of QEC cycles, $V=\Theta(d^2r)$ is the spacetime volume of the detector graph corresponding to the QEC circuit, $N_{\mathrm r}=\Theta(d^2)$ is the number of detector nodes per cycle, and $\alpha$ is the empirical Sparse-Blossom scaling exponent. 
Under the additional scaling assumption $r=\Theta(d)$, the parallel matching and reweighting stages of candidate generation have the finite-range inferred scaling $O(V^{1.11\text{--}1.13})$. 
For fixed algorithmic budgets, Diting admits polynomial worst-case time and space bounds, whereas the corresponding bounds for uncapped Tesseract are exponential.

For brevity, we label each mechanism used by Diting with the labeling rules detailed in Table~\ref{tab:mechanisms}.

The rest of this paper is organized as follows. Sec.~\ref{sec:standard-correlated-matching} reviews standard correlated matching ($M_0$) and identifies the limitations arising from one-way reweighting and decisions based on a single error configuration. Sec.~\ref{sec:single-matched-edge_masking} introduces deterministic candidate generation through single-matched-edge masking ($M_1$) and defines the candidate depth $K$. Sec.~\ref{sec:bidirectional-weight-update} presents bidirectional reweighting ($M_2$). Sec.~\ref{sec:source-target-complementary-matching} introduces source-side ($M_3$) and target-side complementary matching ($M_4$). Sec.~\ref{sec:logical-class-aggregation} describes candidate scoring, matching synthesis and small-positive-cycle logical-class aggregation, which together form $M_5$. Sec.~\ref{sec:benchmark} evaluates these mechanisms, reporting candidate-depth saturation and comparing the accuracy of Diting, Libra and Tesseract using experimental data from Zuchongzhi 3.2 and Willow. Sec.~\ref{sec:scalability} analyzes the time and space costs of  Diting, Libra and Tesseract. Finally, Sec.~\ref{conclusions} summarizes the main results.

\begin{table}[!htbp]
    \caption{\label{tab:mechanisms}
    Labeling rules for the mechanisms used by Diting.}
    \begin{ruledtabular}
    \begin{tabular}{lp{0.55\columnwidth}l}
    Label & Mechanism & Section \\
    \hline
    $M_0$ & Standard correlated matching & \ref{sec:standard-correlated-matching} \\
    $M_{1}$ & Single-matched-edge masking & \ref{sec:single-matched-edge_masking} \\
    $M_2$ & Bidirectional reweighting & \ref{sec:bidirectional-weight-update} \\
    $M_3$ & Source-side complementary matching & \ref{sec:source-target-complementary-matching} \\
    $M_4$ & Target-side complementary matching & \ref{sec:source-target-complementary-matching} \\
    $M_5$ & Candidate scoring \& matching synthesis \& logical-class aggregation & \ref{sec:logical-class-aggregation} \\
    \end{tabular}
    \end{ruledtabular}
\end{table}

\section{Standard correlated matching}
\label{sec:standard-correlated-matching}

We first review the standard correlated matching~\cite{fowler2013optimal} that serves as the
foundation for Diting and Libra.  

A DEM consists of elementary error mechanisms.  Each mechanism $e$ occurs with probability $p_e$, triggers a set of detectors $\partial e$ and may flip a logical observable vector $\ell(e)$.  In a graphlike approximation, an error mechanism with one or two detectors is represented as a boundary edge or an ordinary edge in a matching graph.  When several mechanisms are merged into the same matching edge $a$, their effective edge probability is the odd-parity probability
\begin{equation}
    P_a = p_{a,1} \oplus p_{a,2} \oplus \cdots,
    \qquad
    p \oplus q = p(1-q) + q(1-p),
\end{equation}
and the matching weight is
\begin{equation}
    w_a = \log \frac{1-P_a}{P_a}.
\end{equation}
MWPM then finds a minimum-weight set of edges whose boundary is the observed syndrome.

For CSS-type decoding, or for detector models that can be separated according to detector type, the DEM is decomposed into two matching graphs, denoted $G_X$ and $G_Z$.  However, the two graphs are not independent.  A single physical fault may generate detector events in both graphs, for example through a $Y$ error or through a multi-detector circuit fault.  Correlated matching keeps track of this information by recording a bonding map between error components in the two graphs.  If an error component $i$ on an $X$-graph edge and an error component $j$ on a $Z$-graph edge originate from the same physical DEM mechanism, we write $j=\phi_{X\rightarrow Z}(i)$.

The standard correlated matching workflow is a one-way conditional reweighting. Here, we use a $Z$-basis memory experiment as an example. Unless otherwise stated, this setting is assumed throughout the paper. In this setting, the standard reweighting direction is $X\rightarrow Z$.  Given a syndrome $\boldsymbol{s}=(\boldsymbol{s}_X,\boldsymbol{s}_Z)$, the decoder first solves
\begin{equation}
    m_X^\star =
    \arg\min_{m_X:\,\partial m_X=\boldsymbol{s}_X}
    \sum_{a\in m_X} w_a^X .
\end{equation}
The selected $X$-graph matching is then treated as a hard condition for
updating the $Z$-graph weights.  For each matched source edge
$a\in m_X^\star$, the decoder distributes probability among the elementary
error components contained in $a$ using the local normalized weights\cite{fowler2013optimal}
\begin{equation}
    q_{a,i} = \frac{p_{a,i}}{\sum_{i'\in a} p_{a,i'}} .
    \label{eq:local_normalized_weights}
\end{equation}
If $i$ is bonded to a target component $j=\phi_{X\rightarrow Z}(i)$, the
probability of component $j$ in the $Z$ graph is replaced by $q_{a,i}$.
After all such replacements, the affected $Z$ edges are reweighted using the same odd-parity rule as above.  The decoder then solves
\begin{equation}
    m_Z^\star =
    \arg\min_{m_Z:\,\partial m_Z=\boldsymbol{s}_Z}
    \sum_{b\in m_Z} \widetilde{w}_b^Z ,
\end{equation}
where $\widetilde{w}_b^Z$ denotes the reweighted target weight.  The final logical prediction is the observable vector induced by the resulting target-graph matching.

This construction injects part of the cross-graph correlation information that independent $X/Z$ matching discards, while retaining the efficiency of MWPM by preserving the matching-graph structure. However, the same construction also exposes two accuracy bottlenecks.

The first bottleneck is the overconfidence of one-way reweighting. The source matching $m_X^\star$ is only the most likely source-graph explanation under the original edge weights of $G_X$. Before being used to reweight $G_Z$, $m_X^\star$ is not selected through a joint inference with $\boldsymbol{s}_Z$. Even if, under the original DEM, the optimal matching on the $Z$ side would be more consistent with another near-degenerate explanation on the $X$ side, the standard workflow does not revise $m_X^\star$. Once $m_X^\star$ is fixed, all subsequent correlated information flows only from $X$ to $Z$. A wrong or nearly degenerate source matching can therefore make a wrong target edge appear artificially likely and can suppress the target edges that would have supported the correct logical class.  In this situation, the target graph is not merely matched with imperfect priors but with priors biased by a fixed source matching. Thus errors that are easier to identify from the target graph, or whose correlated structure is only visible after considering both graphs, may be missed. 

The second bottleneck is single-configuration selection. Standard correlated matching produces one pair of matchings, $(m_X^\star,m_Z^\star)$, and therefore one representative physical-error configuration and one logical class. This procedure approximates most likely error decoding rather than maximum-likelihood decoding over logical classes. For a physical error configuration $E$, we use $\partial E$ to denote the modulo-two sum of the detector boundaries of its constituent mechanisms, and $\ell(E)$ to denote the corresponding modulo-two sum of their logical observable flips. The logical-class decision should compare
\begin{equation}
    \boldsymbol{\lambda}^\star =
    \arg\max_{\boldsymbol{\lambda}}
    \sum_{\substack{E:\,\partial E=\boldsymbol{s}\\
                    \ell(E)=\boldsymbol{\lambda}}}
    P(E),
\end{equation}
where the sum ranges over all physical error configurations compatible with the syndrome and belonging to logical class $\boldsymbol{\lambda}$\cite{bravyi2014efficient}. By contrast, correlated matching retains only a single representative configuration and returns its logical class.  It therefore discards degeneracy: many moderately likely configurations in the correct logical class can collectively outweigh the single most likely configuration in an incorrect logical class.

This limitation can become more pronounced as the code distance and the number of correction cycles increase. Larger spacetime decoding graphs contain more distinct physical error configurations that project to the same syndrome, which can increase the importance of degeneracy. A decoder that retains only one configuration cannot distinguish between a class supported by many plausible explanations and a class supported by one highly probable explanation.

These observations motivate the mechanisms used by Diting, which are introduced in the following sections. Fig.~\ref{fig:diting_overview} illustrates the overall architecture of the Diting decoder. Diting operates on the given DEM and avoids constructing ensembles of perturbed DEMs or the corresponding matching graphs. Instead, it deterministically expands the set of candidate error configurations considered by correlated matching and uses SPC-based logical-class aggregation to approximate maximum-likelihood logical-class decision.

\section{Single-matched-edge masking}
\label{sec:single-matched-edge_masking}
\begin{figure*}[t]
    \centering
    \includegraphics[width=0.82\textwidth]{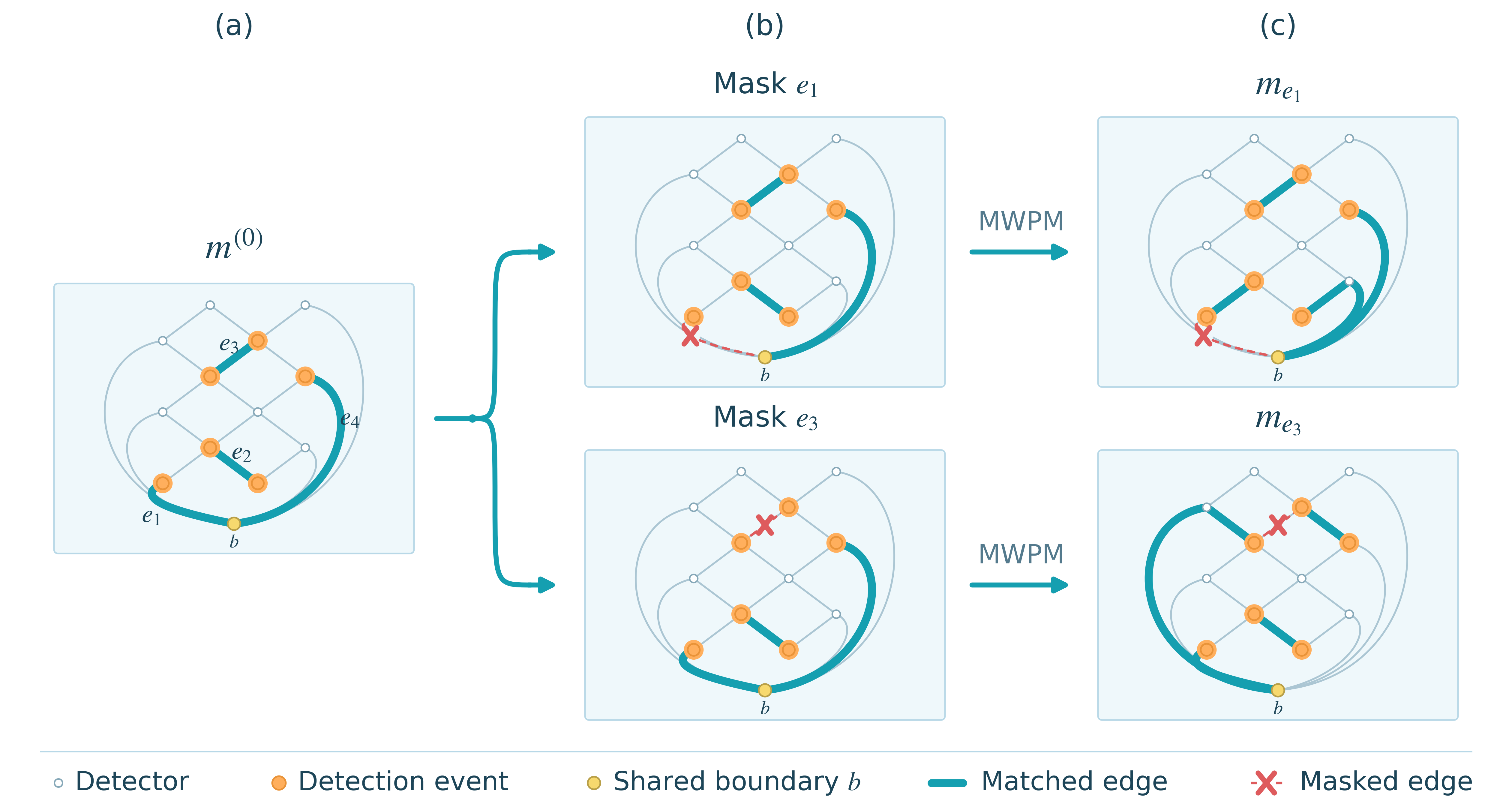}
    \caption{
    Single-matched-edge masking ($M_1$). All boundary vertices are identified with a single shared boundary vertex $b$. This vertex has no prescribed syndrome parity, allowing multiple matching paths to terminate at $b$.
    (a) The initial $X$-graph matching $m^{(0)}$
    consists of the four edges $e_1,\ldots,e_4$.
    (b) Two independent trials temporarily assign
    a large blocking weight to $e_1$ and $e_3$,
    respectively. Original edge weights are restored
    between trials.
    (c) Matching again for the same syndrome
    to obtain the rematched solutions $m_{e_1}$
    and $m_{e_3}$.
    The initial matching is retained, duplicate
    rematches are discarded, and at most $K$
    distinct matchings are kept in total.
    }
    \label{fig:single-matched-edge-masking}
\end{figure*}

This section defines $M_1$ (single-matched-edge masking), the primary mechanism used to generate a matching set on one matching graph, as illustrated in Fig.~\ref{fig:single-matched-edge-masking}

A \emph{{\textbf{matching set}}} is a set of distinct matchings of that graph and is denoted by $\mathcal{M}$.
Let $m_X$ and $m_Z$ denote matchings on $G_X$ and $G_Z$, respectively; each is an edge set of the corresponding matching graph.
A paired candidate is a pair $(m_X,m_Z)$ and is assembled only in Secs.~\ref{sec:bidirectional-weight-update} and \ref{sec:source-target-complementary-matching}; \emph{\textbf{paired-candidate sets}}, or \emph{\textbf{candidate sets}} for short, are denoted by $\mathcal{C}$ or $\mathcal{T}$.

Let $G$ be one of the matching graphs, with vertex
set $\mathcal V(G)$, edge set $\mathcal A(G)$,
and edge weights $w_a$ for $a\in\mathcal A(G)$. Let $s$ be the syndrome restricted to this graph. A standard MWPM returns a minimum-weight edge set
\begin{equation}
    m^{(0)} = \operatorname{MWPM}(G,s).
\end{equation}

Starting from $m^{(0)}$, Diting constructs a matching set of distinct matchings with candidate depth $K$. The initial matching $m^{(0)}$ is always retained, so $K=1$ recovers the single-candidate behavior of standard correlated matching. For $K>1$, Diting examines the matched edges $a\in m^{(0)}$. For each edge $a$, the decoder temporarily masks $a$ by assigning it a large blocking weight intended to prevent it from being matched again, and then solves MWPM again for the same syndrome:
\begin{equation}
    m_a
    =
    \operatorname{MWPM}
    \bigl(G\mid a\ \mathrm{blocked},s\bigr).
\end{equation}

The masking procedure requires an ordering of the edges in
$m^{(0)}$ to be specified before the trials begin, although
this ordering is not unique. In this work, matched edges
are examined in the order returned by the initial matching
solver, without additional sorting by edge weight or
endpoint index. This sequence is fixed before masking
and is used throughout the construction of the matching
set. Because construction stops once $K$ distinct
matchings have been retained, different edge orderings
may yield different retained matching sets when this
limit is reached before all edges have been examined.
For a fixed initial matching and deterministic MWPM
tie-breaking, completing all masking trials without
truncation by $K$ yields the same set of distinct
matchings regardless of the trial order.

Each MWPM re-solve with one blocked edge constitutes a masking trial. Each masking trial requires its corresponding initial matching, whose edges determine the blocking choices. Once that matching is available, the trials may also be parallelized. The resulting matching $m_a$ is appended to the matching set only if it is distinct from all previously retained matchings; otherwise, it is discarded as a duplicate. Construction of the matching set terminates when either $K$ distinct matchings have been retained or every edge in $m^{(0)}$ has been examined.

For a given syndrome $s$, let $n_{\mathrm m}(s)$ denote the number of matched edges in the corresponding initial solution $m^{(0)}$. Because masking is applied only to edges in $m^{(0)}$, at most $n_{\mathrm m}(s)$ masking trials can be performed for syndrome $s$. Including the initial matching, the procedure can therefore return at most $n_{\mathrm m}(s)+1$ distinct matchings.

Let $\mathcal{S}_{\mathrm{bench}}$
denote the set of observed syndromes, and define
\begin{equation}
    N_{\mathrm m}
    =
    \max_{s\in\mathcal{S}_{\mathrm{bench}}}
    n_{\mathrm m}(s).
\end{equation}
For a fixed decoding graph and noise model, $N_{\mathrm m}$ is the maximum initial-matching size observed in the finite benchmark sample $\mathcal S_{\mathrm{bench}}$.

Let $K'$ be the number of distinct matchings retained for syndrome $s$. The resulting matching set is
\begin{equation}
    \mathcal{M}_{K}(G,s)
    =
    \{m^{(0)},m^{(1)},\ldots,m^{(K'-1)}\},
\end{equation}
with
\begin{equation}
    K'
    \leq
    \min\!\left\{K,n_{\mathrm m}(s)+1\right\}
    \leq
    \min\!\left\{K,N_{\mathrm m}+1\right\}
    \leq K .
    \label{eq:candidate-count-bound}
\end{equation}
Thus, when $K\geq N_{\mathrm m}+1$, increasing $K$ cannot further enlarge the matching set for any syndrome in $\mathcal{S}_{\mathrm{bench}}$. The inequality may still be strict because different masking trials can produce the same rematched solution. The bound in Eq.~\eqref{eq:candidate-count-bound} applies to the matching set generated from a single initial matching $m^{(0)}$ on one matching graph. The total candidate count across the forward, backward, and complementary-matching branches is specified separately in Secs.~\ref{sec:bidirectional-weight-update} and \ref{sec:source-target-complementary-matching}.

\section{Bidirectional Reweighting}
\label{sec:bidirectional-weight-update}
This section defines $M_2$ (bidirectional reweighting).

$M_1$ increases the number of error configurations considered by the decoder. However, if all candidates are still generated from a single directed reweighting, the decoder inherits an important asymmetry from standard correlated matching. In a $Z$-basis memory experiment, the reweighting direction is $X \rightarrow Z$ in correlated matching. This strategy is effective when the source-graph matching is reliable, but it can become overconfident when the source-graph matching is wrong.

Diting reduces this one-way bias by adding a backward reweighting chain. In addition to the conventional forward chain $X \rightarrow Z$, it constructs a backward chain $Z \rightarrow X \rightarrow Z$ . The first step of the backward chain treats a $Z$ graph as the source graph and uses it to reweight the $X$ graph. The reweighted $X$ graph is then matched, and the resulting $X$-graph matching is used to reweight the target $Z$ graph. In the backward chain, $M_1$ is performed on the source $Z$ graph to return a matching set.

The paired candidates produced by the backward chain are not used as independent hard decisions; they are added to the same candidate set as the forward-chain paired candidates.

\section{Source-side and target-side complementary matching}
\label{sec:source-target-complementary-matching}
This section defines $M_3$ (source-side complementary matching) and $M_4$ (target-side complementary matching).

To increase the number of paired candidates, complementary matching, whose implementation details are shown in Appendix~\ref{app:complementary-augmented-z}, is performed on the source $Z$-graph ($M_3$) in the backward chain and the target $Z$-graph ($M_4$) in both chains.

In the single-logical-observable $Z$-basis memory experiment considered here, $M_3$ enables source-candidate generation in both logical classes of the backward chain. However, the source $X$ graph in the forward chain carries no logical observable, and therefore $M_3$ cannot be applied to it.

Now the paired candidates can be divided into forward and backward sets. For $A,B\in\{X,Z\}$ with $A\ne B$, let $G_B[m_A]$ denote the graph $G_B$ after being reweighted using a matching $m_A$ on $G_A$. In this section, a paired candidate is a matching pair $(m_X,m_Z)$. Two paired candidates are identical if and only if their respective $X$- and $Z$-matching edge sets are identical. Every set denoted by $\mathcal{M}$ is a matching set, whose elements are matchings on one graph. The sets $\mathcal C_0^{(K)}$, $\mathcal C_1^{(K)}$,
$\mathcal C_2^{(K)}$, the corresponding sets for individual
branches, and the sets denoted by $\mathcal T$ contain
distinct matching pairs.
The pool $\mathcal C_3^{(K)}$, defined below, contains
distinct error configurations in the original DEM. Applying $M_1$ to the source $X$ graph gives the matching set
\begin{equation}
    \mathcal{M}_K(G_X,\boldsymbol{s}_X)
    = \{m_X^{(i)}\}_{i=0}^{K_X'-1},
    \qquad K_X'\le K .
\end{equation}
The forward paired candidates are defined by
\begin{equation}
\begin{aligned}
    m_{Z|X}^{(i)}
    &=\operatorname{MWPM}
      \bigl(G_Z[m_X^{(i)}],\boldsymbol{s}_Z\bigr),\\
    \mathcal{C}_{\mathrm{fwd}}^{(K)}
    &=\left\{
      \bigl(m_X^{(i)},m_{Z|X}^{(i)}\bigr)
      \,\middle|\,0\le i<K_X'
      \right\},
\end{aligned}
\end{equation}
and therefore
\begin{equation}
    \left|\mathcal{C}_{\mathrm{fwd}}^{(K)}\right|
    =K_X'\le K .
\end{equation}

Since $G_Z$ carries one logical observable, let $L_Z(m_Z)\in\{0,1\}$ denote the logical class of a $Z$-graph matching $m_Z$. For each $\lambda\in\{0,1\}$, the constraint $L_Z(m_Z)=\lambda$ is imposed by the augmented syndrome
\begin{equation}
    \boldsymbol{s}_Z^{\mathrm{aug}}(\lambda)
    =
    (\boldsymbol{s}_Z,\lambda),
    \label{eq:augmented-z-syndrome}
\end{equation}
where the final coordinate is the syndrome bit of the virtual detector $v_0$ defined in Eq.~\eqref{eq:virtual-observable-detectors}. The augmented $Z$ graph is constructed as described in Appendix~\ref{app:complementary-augmented-z}. Applying $M_1$ to the $Z$ graph, with every MWPM solve restricted to matchings satisfying $L_Z(m_Z)=\lambda$, gives the matching set $\mathcal{M}_K^{(\lambda)}(G_Z,\boldsymbol{s}_Z)$:
\begin{equation}
    \mathcal{M}_K^{(\lambda)}(G_Z,\boldsymbol{s}_Z)
    =\{m_Z^{(\lambda,j)}\}_{j=0}^{K_{Z,\lambda}'-1},
    \qquad K_{Z,\lambda}'\le K .
    \label{eq:complementary_source_set}
\end{equation}
Each $m_Z^{(\lambda,j)}$ generates a backward paired candidate through
\begin{equation}
\begin{aligned}
    m_{X|Z}^{(\lambda,j)}
    &=\operatorname{MWPM}
      \bigl(G_X[m_Z^{(\lambda,j)}],\boldsymbol{s}_X\bigr),\\
    m_{Z|X|Z}^{(\lambda,j)}
    &=\operatorname{MWPM}
      \bigl(G_Z[m_{X|Z}^{(\lambda,j)}],\boldsymbol{s}_Z\bigr).
\end{aligned}
\end{equation}
Thus,
\begin{equation}
\begin{aligned}
    \mathcal{C}_{\mathrm{bwd}}^{(K)}
    =\Bigl\{&
      \bigl(m_{X|Z}^{(\lambda,j)},
            m_{Z|X|Z}^{(\lambda,j)}\bigr)
      \,\Bigm|\\
      &\lambda\in\{0,1\},\;
       0\le j<K_{Z,\lambda}'
      \Bigr\},
\end{aligned}
\end{equation}
with
\begin{equation}
    \left|\mathcal{C}_{\mathrm{bwd}}^{(K)}\right|
    \le K_{Z,0}'+K_{Z,1}'\le 2K .
\end{equation}

After applying $M_1$, $M_2$, and $M_3$, the combined candidate set is
\begin{equation}
\begin{aligned}
    \mathcal{C}_0^{(K)}
    &=\mathcal{C}_{\mathrm{fwd}}^{(K)}
      \cup\mathcal{C}_{\mathrm{bwd}}^{(K)},\\
    \left|\mathcal{C}_0^{(K)}\right|
    &\le K_X'+K_{Z,0}'+K_{Z,1}'\le 3K .
\end{aligned}
\end{equation}

$M_3$ generates additional source matchings for the backward $Z\rightarrow X\rightarrow Z$ chain, whereas $M_4$ applies complementary matching to the target graph. As shown in Fig.~\ref{fig:diting_overview}, applying $M_4$
generates the initial target paired-candidate set
$\mathcal C_1^{(K)}$ from $\mathcal C_0^{(K)}$, with
\begin{equation}
    \left|\mathcal C_1^{(K)}\right|
    \le 2K_X'+2K_{Z,0}'+2K_{Z,1}'\le 6K .
\end{equation}

The $6K$ bound above concerns the initial target paired candidates in $\mathcal{C}_1^{(K)}$ obtained by decoding the two logical classes. 

Let $\mathcal{M}_X^{(K)}$ denote the set of distinct
$X$-graph matchings appearing as the first component of
a paired candidate in $\mathcal{C}_0^{(K)}$.
In both the forward and backward branches, the terminal
$Z$-graph matching is obtained as
$\operatorname{MWPM}(G_Z[m_X],\boldsymbol{s}_Z)$.
With a fixed deterministic tie-breaking rule, this matching
is uniquely determined by $m_X$.
Since identical matching pairs are counted only once in
$\mathcal{C}_0^{(K)}$, its elements are in one-to-one
correspondence with those of $\mathcal{M}_X^{(K)}$. Therefore,
\begin{equation}
    \left|\mathcal{M}_X^{(K)}\right|
    = \left|\mathcal{C}_0^{(K)}\right|
    \le 3K .
    \label{eq:m4-x-matching-bound}
\end{equation}
For each $m_X\in\mathcal{M}_X^{(K)}$, let $G_Z^{\mathrm{aug}}[m_X]$ denote the observable-augmented counterpart of $G_Z[m_X]$, constructed as described in Appendix~\ref{app:complementary-augmented-z} with the same reweighted
probabilities.

We use $\mu\in\{0,1\}$ for the target logical class, while $\lambda$
labels the source logical class in the backward chain. The source class
$\lambda$ does not fix the logical class of the terminal $Z$ matching.
To impose the target class $\mu$, the augmented syndrome is given by the same rule as Eq.~\eqref{eq:augmented-z-syndrome},
\begin{equation}
    \boldsymbol{s}_Z^{\mathrm{aug}}(\mu)
    =
    (\boldsymbol{s}_Z,\mu),
    \label{eq:m4-target-augmented-syndrome}
\end{equation}
where the final coordinate is the syndrome bit of the virtual detector $v_0$ defined in Eq.~\eqref{eq:virtual-observable-detectors}, as in Eq.~\eqref{eq:augmented-z-syndrome}.

For each $\mu$, the initial matching on the augmented target graph is
\begin{equation}
    \widetilde m_Z^{(\mu,0|m_X)}
    =
    \operatorname{MWPM}
    \bigl(
      G_Z^{\mathrm{aug}}[m_X],
      \boldsymbol{s}_Z^{\mathrm{aug}}(\mu)
    \bigr).
    \label{eq:m4-target-class-candidates}
\end{equation}
Applying $M_1$ to this matching generates additional matchings within the same target class. For each edge $a\in\widetilde m_Z^{(\mu,0|m_X)}$, its weight is temporarily increased to a large blocking value, and the masking trial solves
\begin{equation}
\begin{aligned}
    \widetilde m_{Z,a}^{(\mu|m_X)}
    =
    \operatorname{MWPM}
    \bigl(
      &G_Z^{\mathrm{aug}}[m_X]\mid a\ \mathrm{blocked},\\
      &\boldsymbol{s}_Z^{\mathrm{aug}}(\mu)
    \bigr).
\end{aligned}
\label{eq:m4-target-masked-candidates}
\end{equation}
As described in Sec.~\ref{sec:single-matched-edge_masking}, duplicate augmented matchings are discarded, and construction of the matching set terminates when $K$ distinct augmented matchings have been retained or every edge in the initial augmented matching has been examined.

Projecting these augmented matchings back to the ordinary $Z$ graph gives the matching set
\begin{equation}
\begin{aligned}
    \mathcal{M}_K^{(\mu)}
    \bigl(G_Z[m_X],\boldsymbol{s}_Z\bigr)
    &=
    \left\{m_Z^{(\mu,j|m_X)}\right\}_{j=0}^{K_{\mu|m_X}'-1},\\
    K_{\mu|m_X}'
    &\le
    \min\left\{K,n_{\mathrm m}^{(\mu|m_X)}+1\right\}
    \le K,
\end{aligned}
\label{eq:m4-target-candidate-list}
\end{equation}
where $K_{\mu|m_X}'$ is the number of distinct projected target matchings
and $n_{\mathrm m}^{(\mu|m_X)}$ is the number of edges in the initial
augmented matching $\widetilde m_Z^{(\mu,0|m_X)}$.

For a fixed $m_X$, the two initial class-constrained matchings are independent and may be executed in parallel. As described in Sec.~\ref{sec:single-matched-edge_masking}, the masking trials may also be parallelized.

As shown in Fig.~\ref{fig:diting_overview}, after $M_4$, $M_1$ further expands the target matching set within each target logical
class. The resulting paired-candidate set is denoted by
$\mathcal{C}_2^{(K)}$.
For each $m_X\in\mathcal{M}_X^{(K)}$, the associated
paired candidates are collected as
\begin{equation}
\begin{aligned}
    \mathcal{T}_K^{(\mu)}(m_X)
    &=
    \left\{
      \bigl(m_X,m_Z^{(\mu,j|m_X)}\bigr)
    \right\}_{j=0}^{K_{\mu|m_X}'-1},\\
    \mathcal{T}_K(m_X)
    &=
    \mathcal{T}_K^{(0)}(m_X)
    \cup
    \mathcal{T}_K^{(1)}(m_X),\\
    \mathcal{C}_2^{(K)}
    &=
    \bigcup_{m_X\in\mathcal{M}_X^{(K)}}\mathcal{T}_K(m_X).
\end{aligned}
\label{eq:m4-cpl-candidate-pool}
\end{equation}

Let $\mathcal C_{2,\mathrm{fwd}}^{(K)}$ and
$\mathcal C_{2,\mathrm{bwd},\lambda}^{(K)}$ denote the
candidate sets generated after target-side masking by
the forward branch and the backward branch with source
logical class $\lambda\in\{0,1\}$, respectively.
Both target logical classes are included in each set.
We define
\begin{equation}
\begin{aligned}
    K''_X
    &:=\left|\mathcal C_{2,\mathrm{fwd}}^{(K)}\right|,\\
    K''_{Z,\lambda}
    &:=\left|\mathcal C_{2,\mathrm{bwd},\lambda}^{(K)}\right|.
\end{aligned}
\label{eq:branch-target-candidate-counts}
\end{equation}
Identical matching pairs are counted only once within
each set. A matching pair appearing in multiple branch
sets is counted once in each of those sets.

For each $m_X$, the two target logical classes contribute at most $2K$
paired candidates in total. Therefore,
\begin{equation}
\begin{aligned}
    \left|\mathcal C_2^{(K)}\right|
    &=
    \sum_{m_X\in\mathcal M_X^{(K)}}
    \left(K'_{0\mid m_X}+K'_{1\mid m_X}\right)\\
    &\le K''_X+K''_{Z,0}+K''_{Z,1}\\
    &\le 2K\left(K'_X+K'_{Z,0}+K'_{Z,1}\right)\\
    &\le 6K^2.
\end{aligned}
\label{eq:m4-cpl-candidate-bound}
\end{equation}
The additional factor of $K$ relative to the initial $6K$ bound comes from applying $M_1$ within each target logical class. 

Each paired candidate in $\mathcal{C}_2^{(K)}$ is mapped
back to an error configuration in the original DEM by
recovery matching (see Sec.~\ref{sec:candidate-scoring}).
Identical recovered error configurations are deduplicated
to form the candidate pool $\mathcal{C}_3^{(K)}$.
Consequently,
$\left|\mathcal{C}_3^{(K)}\right|
\le \left|\mathcal{C}_2^{(K)}\right|\le 6K^2$. This is only a worst-case upper bound for $\mathcal{C}_3^{(K)}$. On experimental data the measured size of the final candidate pool remains far smaller than $6K^2$; see Appendix~\ref{app:candidate_pool_size}.

The configurations in $\mathcal{C}_3^{(K)}$ are subsequently
scored and aggregated by logical class in $M_5$. It should be noted that candidate scoring uses the original DEM probabilities, so neither the virtual detector nor the temporary blocking weight contributes to the candidate score.
\section{Logical-Class Aggregation}
\label{sec:logical-class-aggregation}

This section defines $M_5$ for the recovered configuration candidate pool $\mathcal{C}_3^{(K)}$ passed from $\mathcal{C}_2^{(K)}$ . 

\subsection{Candidate scoring}
\label{sec:candidate-scoring}

Let $\mathcal{E}$ denote the set of elementary error mechanisms in the original DEM. As in Sec.~\ref{sec:standard-correlated-matching}, a physical error configuration is a subset of $\mathcal{E}$. Let $c=(m_X,m_Z)$ denote a paired candidate passed to $M_5$. The  recovery matching described below returns the configuration $E(c)\subseteq\mathcal{E}$ associated with $c$.

Following Harmony~\cite{shutty2026efficient}, Diting constructs an edge decomposition graph from the selected $X$- and $Z$-matching edges. Vertices represent error mechanisms in $X$ or $Z$ graph, an edge joins two mechanisms that form one hyperedge in the original DEM, and a boundary edge represents an unpaired edge-like mechanism. The recovery matching on this graph returns a compatible error configuration $E(c)$ in the original DEM, which satisfies
\begin{equation}
    \partial E(c)=\boldsymbol{s}.
    \label{eq:m5-candidate-validity}
\end{equation}
It is assigned to the logical class $\lambda(c)=\ell(E(c))\in\{0,1\}$. Identical recovered configurations are deduplicated, and the resulting candidate set is $\mathcal{C}_{3}^{(K)}$.

Using the original DEM probabilities, the candidate score is
\begin{equation}
    S(E)=\sum_{e\in E}w_e,
    \qquad
    w_e=\log\frac{1-p_e}{p_e}.
    \label{eq:candidate-score}
\end{equation}

\subsection{Matching synthesis}
\label{sec:matching-synthesis}

For each represented logical class $\lambda$, Diting initializes $E_{\lambda}^{\star}$ as the lowest-score configuration recovered
from candidates of that class in $\mathcal{C}_{3}^{(K)}$.
For each represented logical class $\lambda$,
every recovered candidate in $\mathcal C_3^{(K)}$
is processed sequentially against the current
representative $E_\lambda^\star$, regardless of
the candidate's own logical class, using the cycle
extraction and logical-operator pairing of
Libra~\cite{jones2024improved}.
For each recovered configuration $E$ and current representative
$E_\lambda^\star$, we decompose $E\oplus E_\lambda^\star$
into connected components through shared detectors in the
original DEM; each component has zero detector boundary
because the two configurations have the same syndrome.
Components with zero logical label are treated as cycles,
while components with the same nonzero logical label are
sorted by relative score and paired, with each component
used at most once, to form additional cycles by XOR.
Each resulting cycle $C$ satisfies $\partial C=0$ and
$\ell(C)=0$, so applying it to $E_\lambda^\star$ preserves
both the syndrome and the logical class.
For a cycle $C$, the relative score is
\begin{equation}
    \Delta S(C\mid E_{\lambda}^{\star})
    =
    S(E_{\lambda}^{\star}\oplus C)
    -
    S(E_{\lambda}^{\star}).
    \label{eq:m5-relative-cycle-score}
\end{equation}
Cycles with negative relative score are applied by XOR,
preserving class $\lambda$.

For a given logical class, one synthesis pass processes
every candidate in $\mathcal{C}_3^{(K)}$ once, in sequence,
against the current class representative.
Two such passes are performed for each represented
logical class. For subsequent SPC aggregation,
a per-class max-heap retains up to $30$ cycles with the smallest
nonnegative relative scores and is cleared whenever the
representative changes. If the second synthesis pass changes the
representative, an additional pass collects SPCs without further
updates.

\subsection{SPC logical-class aggregation}
\label{sec:spc-aggregation}

Following Libra~\cite{jones2024improved}, retained cycles are grouped
into the connected components $\mathcal{G}_{\lambda}$ of a
cycle-overlap graph, where two cycles are adjacent when they share
an original-DEM error id. Distinct groups have disjoint error-id
support, so their contributions factorize.

For each group $g$, let $\mathcal{X}_g$ contain the distinct XOR
states generated by subsets of its cycles, including the empty
state. All subsets are considered for $|g|<10$; for $|g|\geq10$,
only subsets containing at most two cycles are considered.
The SPC class free-energy score is
\begin{equation}
\begin{aligned}
    A_{\lambda}^{(K)}
    &=
    S(E_{\lambda}^{\star}) \\
    &\quad -
    \sum_{g\in\mathcal{G}_{\lambda}}
    \log\!\left[
        \sum_{C\in\mathcal{X}_g}
        e^{-\Delta S(C\mid E_{\lambda}^{\star})}
    \right].
\end{aligned}
\label{eq:m5-class-free-energy}
\end{equation}
This score approximates the negative logarithm of the logical-class
probability up to a class-independent additive constant.
The decoder selects the represented class with the smallest
$A_{\lambda}^{(K)}$.

\section{Benchmark}
\label{sec:benchmark}
We evaluate Diting in five stages, presented in Sec. \ref{sec:benchmark_m1_m5}-\ref{sec:benchmark-final-accuracy}. Sec.~\ref{sec:benchmark_m1_m5} determines the candidate depth K and evaluates the joint contribution of performing $M_1$ on the source graph and $M_5$. Sec.~\ref{sec:benchmark_m2} and Sec.~\ref{sec:benchmark_m3}  isolate the incremental effects of $M_2$ and $M_3$, respectively. Sec.~\ref{sec:benchmark_m4} evaluates the joint contribution of performing $M_4$ and $M_1$ on the target graph. Finally, we benchmark Diting against Libra and Tesseract using experimental data (from Zuchongzhi 3.2 and Willow) in Sec.~\ref{sec:benchmark-final-accuracy}.

\begin{table*}[!tbp]
\caption{\label{tab:benchmark-configurations}
Benchmark decoder configurations. The symbol $D$ denotes a decoder
variant. The subscripts identify configurations and do not, by
themselves, imply a hierarchy or an inclusion relation.
The superscript $(K)$ indicates dependence on the candidate depth $K$.
$M_{1,\mathrm{src}}$ and $M_{1,\mathrm{tgt}}$ denote
$M_1$ on the source and target graphs, respectively.}
\begin{ruledtabular}
\begin{tabular}{llp{0.48\textwidth}}
Decoder variant & Enabled mechanisms & Description \\
\hline

$D_{\mathrm{CM}}$ &
$M_0$ &
Standard correlated-matching baseline \\

$D_{\mathrm{fwd}}^{(K)}$ &
$M_0+M_{1,\mathrm{src}}+M_5$ &
Forward candidate generation with SPC logical-class aggregation \\

$D_{\mathrm{bi}}^{(K)}$ &
$M_0+M_{1,\mathrm{src}}+M_2+M_5$ &
Bidirectional candidate generation with SPC logical-class aggregation \\

$D_{\mathrm{src}}^{(K)}$ &
$M_0+M_{1,\mathrm{src}}+M_2+M_3+M_5$ &
Bidirectional candidate generation with source-side complementary matching and SPC logical-class aggregation \\

$D_{\mathrm{tc}}^{(K)}$ &
$M_0+M_{1,\mathrm{src}}+M_2+M_3+M_4+M_5$ &
Bidirectional candidate generation with source- and target-side complementary matching, and SPC logical-class aggregation, without edge masking on the target graph \\

$D_{\mathrm{tm}}^{(K)}$ &
$M_0+M_{1,\mathrm{src}}+M_2+M_3+M_{1,\mathrm{tgt}}+M_5$ &
Bidirectional candidate generation with source-side complementary matching, edge masking on the target graph and SPC logical-class aggregation, without target-side complementary matching \\

$D_{\mathrm{Diting}}^{(K)}$ &
$M_0+M_{1,\mathrm{src}}+M_2+M_3+M_4+M_{1,\mathrm{tgt}}+M_5$ &
Complete Diting which enables all mechanisms\\

\end{tabular}
\end{ruledtabular}
\end{table*}

\subsection{Benchmark configurations}
\label{sec:benchmark-configurations}

For clarity, Table~\ref{tab:benchmark-configurations} summarizes the benchmark configurations used in the following experiments. Each decoder variant used in the experiments is denoted by $D$. The subscript identifies the decoder variant, while the superscript $(K)$ indicates that the decoder depends on the candidate depth $K$. 

We generate the simulated data with Stim\cite{gidney2021stim} under depolarizing noise at a physical error rate of $p=0.003$. The experimental data are obtained from Zuchongzhi 3.2~\cite{he_experimental_2025} and Willow~\cite{google2025quantum}. For decoding the Zuchongzhi 3.2 data, we use the calibrated circuit-level noise model of Ref.~\cite{he_experimental_2025} as the base DEM. For decoding the Willow data, we use the SI1000 noise model in \texttt{circuit\_noisy\_si1000.stim}, as used in Ref.~\cite{google2025quantum}, as the base DEM.

\begin{figure}[htb]
    \centering
    \includegraphics[width=1\linewidth]{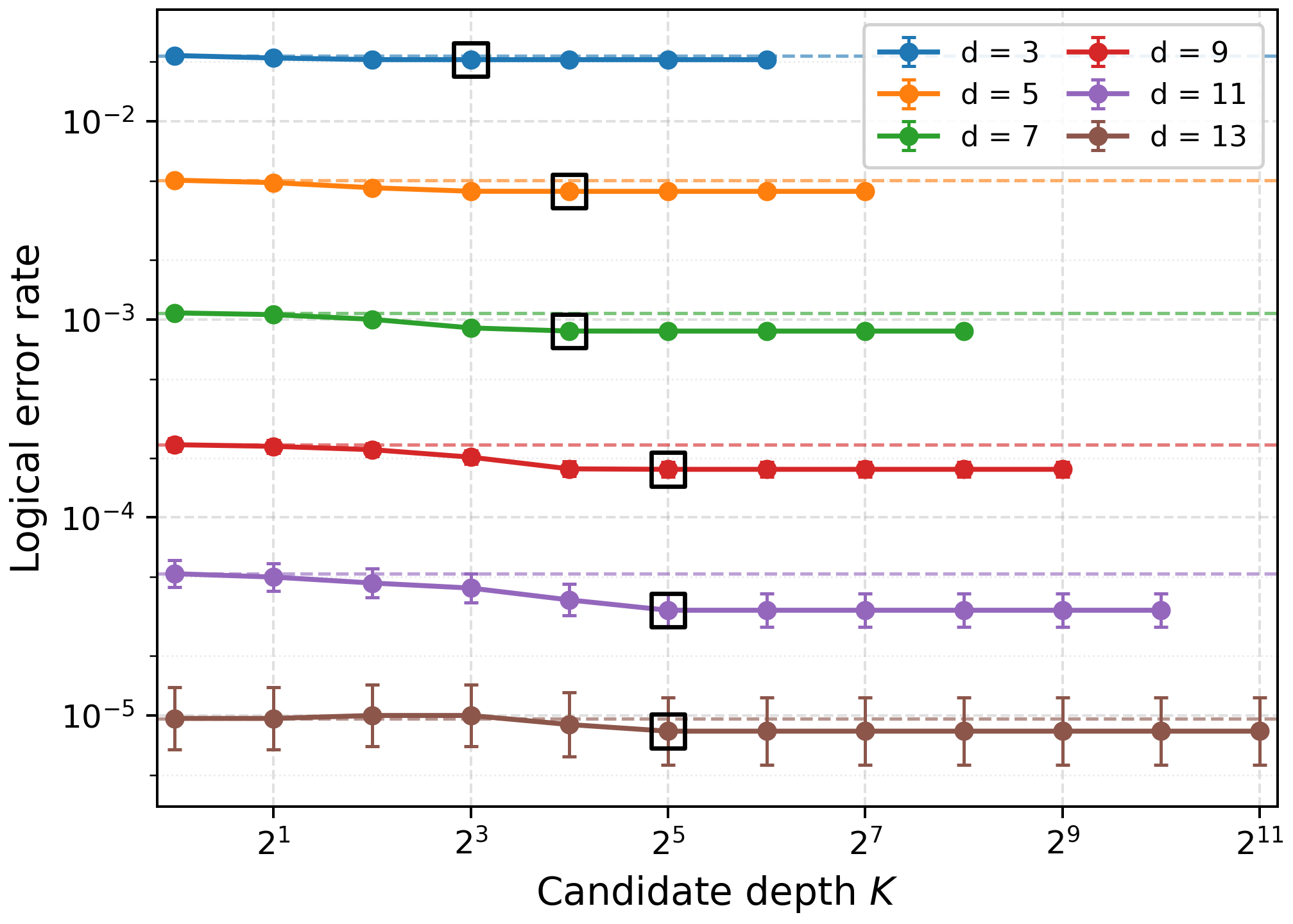}
    \caption{Candidate-depth scans for $D_{\mathrm{fwd}}^{(K)}$ with the number of error-correction cycles fixed at $r=13$ and the physical error rate fixed at $p=0.003$. Each condition is evaluated using $3\times10^{6}$ shots. The saturation point is defined as the first scanned $K$ whose logical-error count is at most one above the minimum observed averaged count.}
    \label{fig:k_saturation_sim_d}
\end{figure}

Error bars in Figs.~\ref{fig:k_saturation_sim_d}--\ref{fig:benchmark_bidirectional_ler}, \ref{fig:ksat_diting_nog_zuchongzhi}, \ref{fig:ksat_diting_nog_willow}, and~\ref{fig:libra_ensemble_size_sat} indicate 95\% Wilson confidence intervals. The meanings and calculation methods of the error bars in Figs.~\ref{fig:exp_accuracy_diting_tesseract_libra_on_zuchongzhi}, \ref{fig:exp_accuracy_diting_tesseract_libra_on_willow},~\ref{fig:lambda_zuchongzhi_willow}, and~\ref{fig:candidate_count_exp} are specified in their respective captions.

\subsection{Candidate-depth saturation and the joint contribution of source-side single-matched-edge masking ($M_{1,\mathrm{src}}$) and logical-class aggregation ($M_5$)}
\label{sec:benchmark_m1_m5}

As discussed in Sec.~\ref{sec:single-matched-edge_masking}, the number of distinct candidates that can be generated is bounded. The decoding improvement obtained by increasing the candidate depth $K$ is therefore expected to saturate. In this section, we examine this saturation using simulated data.

\begin{figure}[htb]
    \centering
    \includegraphics[width=1\linewidth]{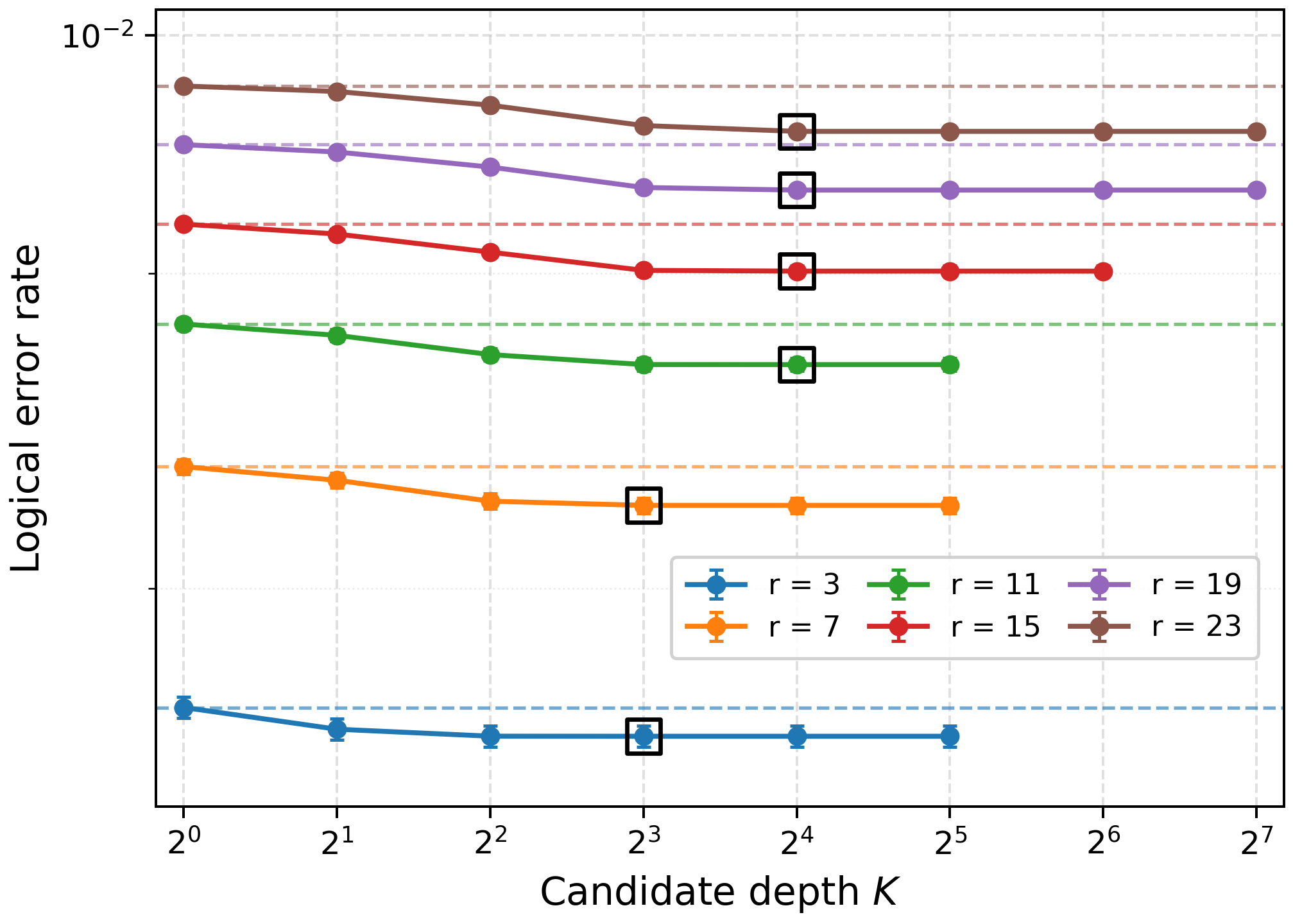}
    \caption{Candidate-depth scans for $D_{\mathrm{fwd}}^{(K)}$ with code distance fixed at $d=5$ and the physical error rate fixed at $p=0.003$. Each point in the curves is evaluated using $3\times10^{6}$ shots. The saturation point is defined as in Fig.~\ref{fig:k_saturation_sim_d}.}
    \label{fig:k_saturation_sim_r}
\end{figure}

\begin{figure}[!htbp]
    \centering
    \includegraphics[width=1\linewidth]{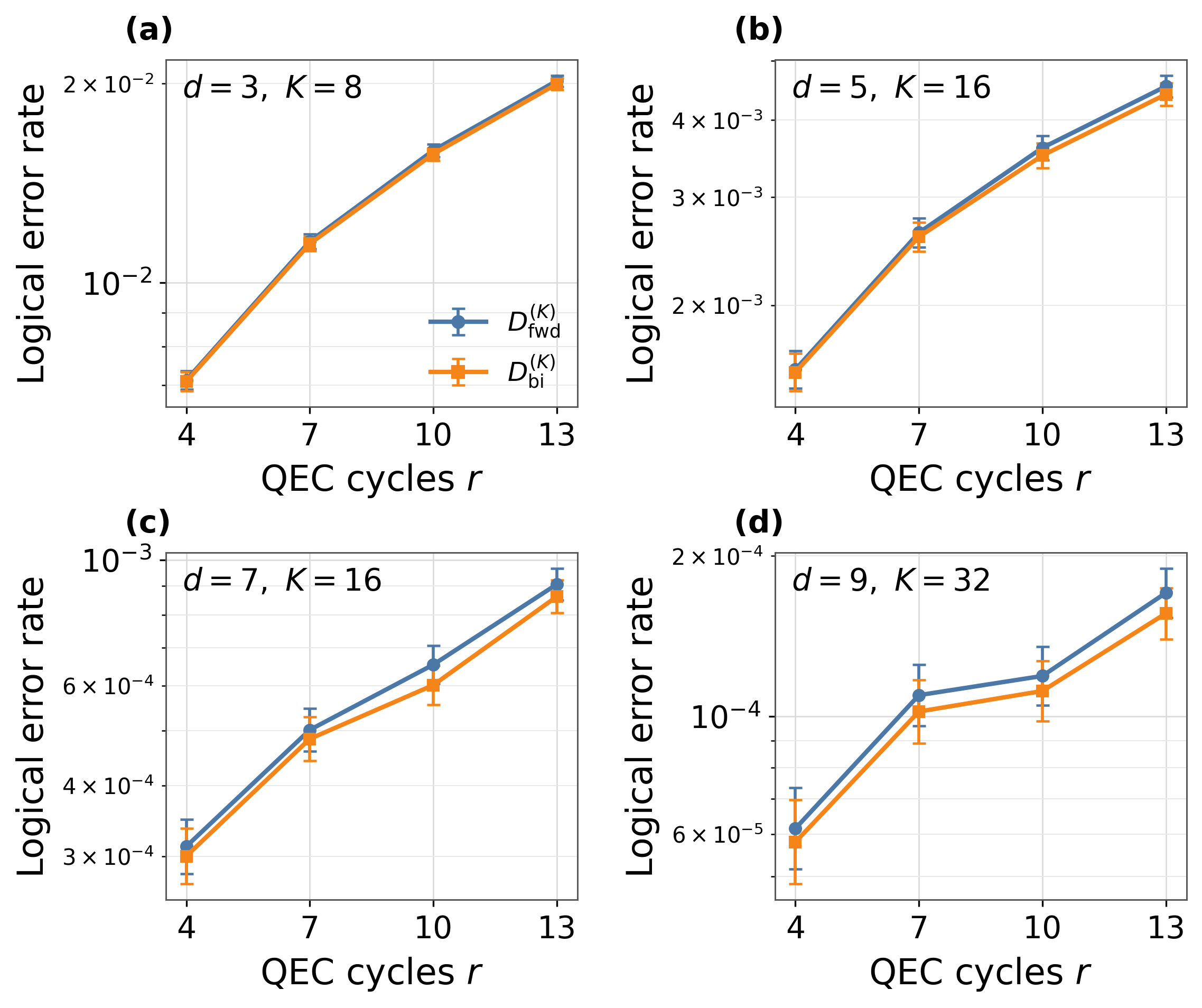}
    \caption{LERs of the forward-only and bidirectional reweighting decoders. Each $(d,r)$ condition uses $N_d$ simulated shots, where $N_3=N_5=5\times10^5$, $N_7=10^6$, and $N_9=2\times10^6$.}
    \label{fig:benchmark_bidirectional_ler}
\end{figure}

Fig.~\ref{fig:k_saturation_sim_d} shows candidate-depth scans of $D_{\mathrm{fwd}}^{(K)}$ for code distance $d=3$--$13$ at a fixed number of QEC cycles $r=13$, whereas Fig.~\ref{fig:k_saturation_sim_r} shows the corresponding scans for $r=3,7,11,15,19,23$ at fixed $d=5$. In both scans, the LER decreases with $K$ and then saturates within statistical uncertainty. 
Over the tested range, $K_{\mathrm{sat}}$ remains small and increases only stepwise, staying far below the circuit spacetime scale $d^2 r$. Besides, Fig.\ref{fig:k_saturation_sim_r} shows only modest variation
in the saturation depth $K_{\mathrm{sat}}$ with $r$.

Note that, in both figures, the leftmost point of each curve (\(K=1\)) coincides with the corresponding standard correlated-matching baseline $D_{\mathrm{CM}}$.  Hence, these two figures also demonstrate that the combination of candidate generation ($M_1$) and SPC logical-class aggregation ($M_5$) provides an effective and stable improvement in decoding accuracy.

\begin{figure*}[!htb]
    \centering
    \includegraphics[width=0.88\linewidth]{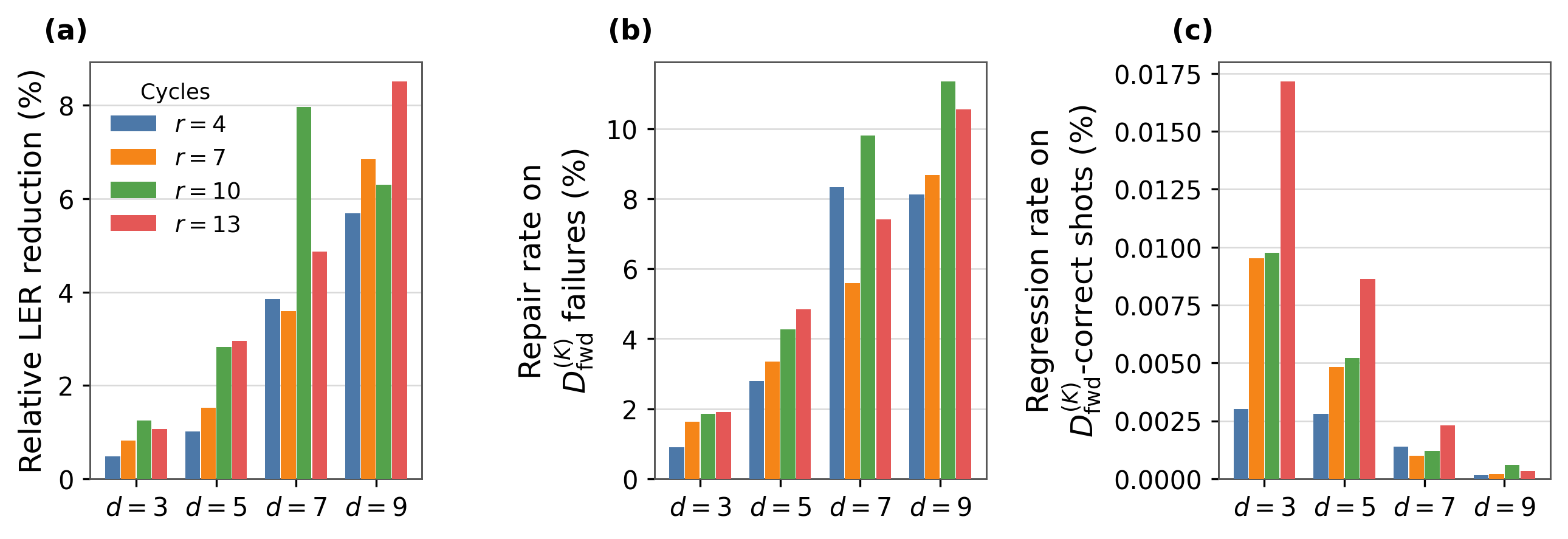}
    \caption{Relative LER reduction, repair rate, and regression rate computed from the paired decoding outcomes underlying Fig.~\ref{fig:benchmark_bidirectional_ler}. Let $F_{\mathrm{fwd}}$ and $F_{\mathrm{bi}}$ denote the sets of decoding-failure shots under $D_{\mathrm{fwd}}^{(K)}$ and $D_{\mathrm{bi}}^{(K)}$, respectively. The relative LER reduction is $(|F_{\mathrm{fwd}}|-|F_{\mathrm{bi}}|)/|F_{\mathrm{fwd}}|$, the repair rate is $|F_{\mathrm{fwd}}\setminus F_{\mathrm{bi}}|/|F_{\mathrm{fwd}}|$, and the regression rate is $|F_{\mathrm{bi}}\setminus F_{\mathrm{fwd}}|/(N_d-|F_{\mathrm{fwd}}|)$.}
    \label{fig:benchmark_bidirectional_gain}
\end{figure*}

\subsection{Contribution of bidirectional reweighting ($M_2$)}
\label{sec:benchmark_m2}
The bidirectional reweighting $M_2$ is designed to mitigate failures caused by overconfident conditioning along the forward-only reweighting chain identified in Sec.~\ref{sec:standard-correlated-matching}. We isolate its contribution on simulated data by comparing
$D_{\mathrm{fwd}}^{(K)}$ with
$D_{\mathrm{bi}}^{(K)}$ on the same shots, with $K$ fixed
to the corresponding saturation depth identified by the forward-reweighting
scan in Sec.~\ref{sec:benchmark_m1_m5}. For each code distance, we use the same $K$ for the backward reweighting because the $X$ and $Z$ graphs have comparable sizes.

To quantify the effect of $M_2$, we compare the two decoder outcomes shot by shot. A repair is a shot decoded incorrectly by $D_{\mathrm{fwd}}^{(K)}$ but correctly by $D_{\mathrm{bi}}^{(K)}$, whereas a regression is a shot decoded correctly by $D_{\mathrm{fwd}}^{(K)}$ but incorrectly by $D_{\mathrm{bi}}^{(K)}$. 

Fig.~\ref{fig:benchmark_bidirectional_ler} compares the LERs of $D_{\mathrm{fwd}}^{(K)}$ and $D_{\mathrm{bi}}^{(K)}$ on the same simulated shots, and Fig.~\ref{fig:benchmark_bidirectional_gain} summarizes the effect of enabling $M_2$ through three metrics: relative LER reduction, repair rate on $D_{\mathrm{fwd}}^{(K)}$ failures, and regression rate on $D_{\mathrm{fwd}}^{(K)}$-correct shots. According to these two figures, the relative advantage of $D_{\mathrm{bi}}^{(K)}$ becomes more pronounced as the code distance increases. 
\subsection{Contribution of source-side complementary matching ($M_3$)}
\label{sec:benchmark_m3}
We isolate $M_3$ by comparing $D_{\mathrm{bi}}^{(K)}$ with $D_{\mathrm{src}}^{(K)}$ on the same simulated shots, with $K$ fixed to the same saturation depth as in Sec.~\ref{sec:benchmark_m2}.

\begin{figure}[!htbp]
    \centering
    \includegraphics[width=0.8\linewidth]{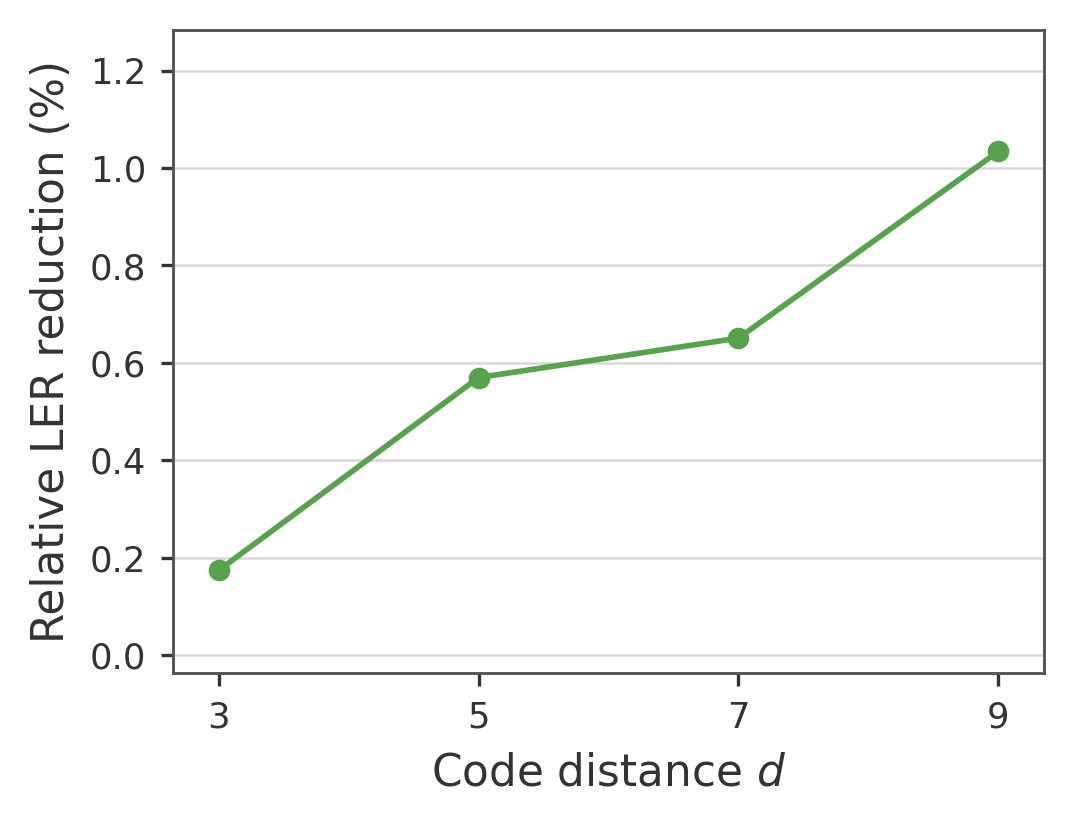}
    \caption{
    Relative logical-error-rate reduction obtained by adding $M_3$ to $D_{\mathrm{bi}}^{(K)}$ at $p=0.003$ and $r=13$. Each point is computed as $(\mathrm{LER}_{\mathrm{bi}}-\mathrm{LER}_{\mathrm{src}})/\mathrm{LER}_{\mathrm{bi}}$, evaluated using $1.5\times 10^{7}$ shots.}
    \label{fig:benchmark_complementary}
\end{figure}

Fig.~\ref{fig:benchmark_complementary} reports a comparison of $D_{\mathrm{bi}}^{(K)}$ with $D_{\mathrm{src}}^{(K)}$. These results show that complementary matching gives a consistent improvement, and the relative LER reduction generally increases with code distance.

\subsection{Joint contribution of target-side complementary matching ($M_4$) and target-side single-matched-edge masking ($M_{1,\mathrm{tgt}}$)}
\label{sec:benchmark_m4}

We evaluate the joint contribution of $M_4$ and $M_{1,\mathrm{tgt}}$ by comparing $D_{\mathrm{Diting}}^{(K)}$ with $D_{\mathrm{src}}^{(K)}$, $D_{\mathrm{tc}}^{(K)}$ and  $D_{\mathrm{tm}}^{(K)}$ on the same simulated shots, with $K$ fixed to the saturation depth as in Sec.~\ref{sec:benchmark_m2}.

\begin{figure}[!htbp]
    \centering
    \includegraphics[width=0.8\linewidth]{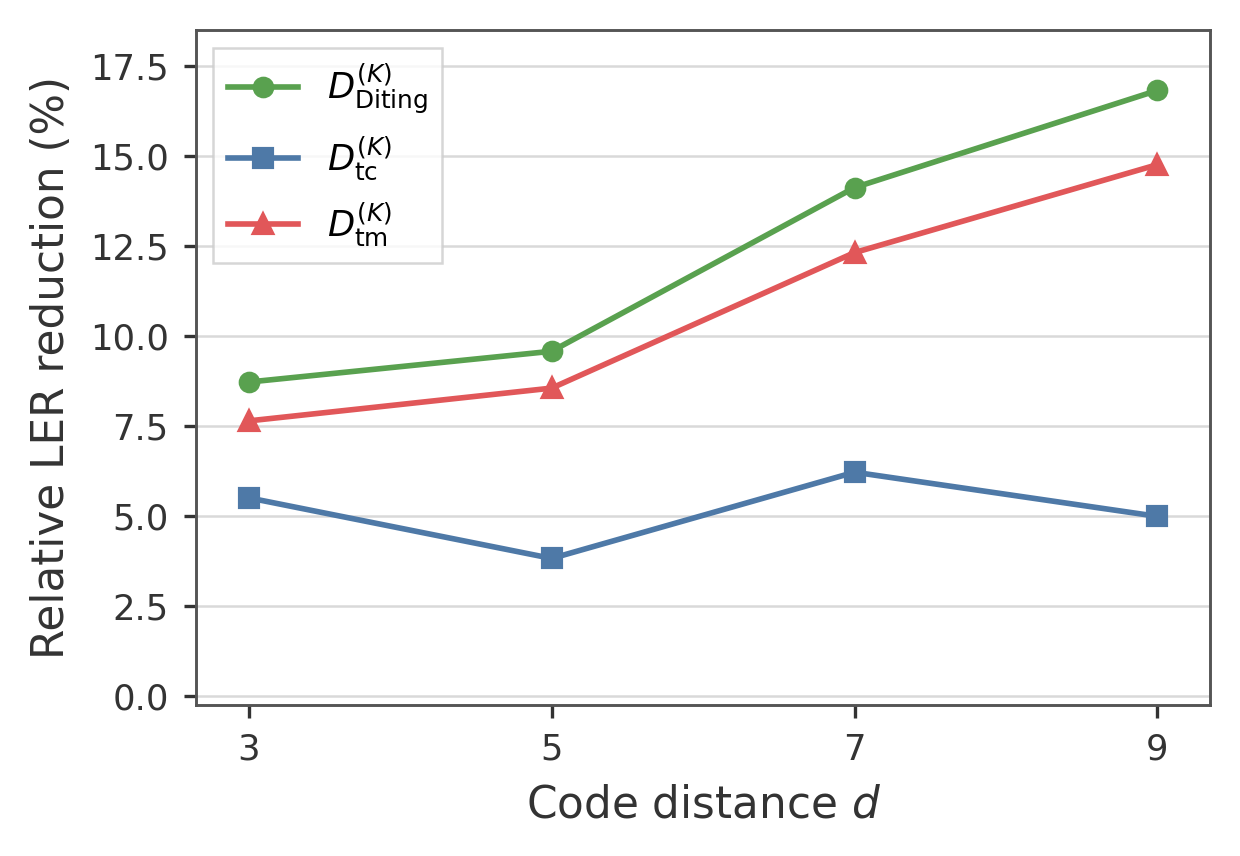}
    \caption{
    Relative logical-error-rate reduction over $D_{\mathrm{src}}^{(K)}$ obtained by adding $M_4$ alone, $M_{1,\mathrm{tgt}}$ alone, and both mechanisms together at $p=0.003$ and $r=13$. Each point is computed as $(\mathrm{LER}_{\mathrm{src}}-\mathrm{LER})/\mathrm{LER}_{\mathrm{src}}$, where $\mathrm{LER}$ denotes the logical error rate of the corresponding decoder variant, evaluated using $3\times 10^6$ shots for $d=3, 5, 7$ and $6\times 10^6$ shots for $d=9$. }
    \label{fig:benchmark_target_complementary}
\end{figure}

Fig.~\ref{fig:benchmark_target_complementary} compares the decoding accuracy gains obtained by adding $M_4$ alone, $M_{1,\mathrm{tgt}}$ alone, and both mechanisms jointly to $D_{\mathrm{src}}^{(K)}$. While each mechanism individually reduces the logical error rate, neither $M_4$ nor $M_{1,\mathrm{tgt}}$ alone achieves the accuracy attained by combining both.

As shown in Fig.~\ref{fig:benchmark_target_complementary}, across the tested code-distance range, adding $M_4$ and $M_{1,\mathrm{tgt}}$ on the target graph gives a consistent reduction in the logical-error rate and the relative improvement increases with code distance. Thus the additional target-side candidates correct more logical-class decisions than they spoil.

\subsection{Accuracy comparison with Tesseract and Libra}
\label{sec:benchmark-final-accuracy}

For each decoder and parameter setting in the experimental benchmarks below, let
$\mathrm{LER}_X(r)$ and $\mathrm{LER}_Z(r)$
denote the logical error rates after $r$ QEC
cycles in the memory-$X$ and memory-$Z$
experiments, respectively, each averaged with
equal weight over the code patches at the
corresponding code distance.
Here, the LER subscripts identify the memory basis.
We define the basis-averaged LER and logical
fidelity as
\begin{equation}
\begin{aligned}
    \overline{\mathrm{LER}}(r)
    &:=\frac{\mathrm{LER}_X(r)
             +\mathrm{LER}_Z(r)}{2},\\
    F(r)
    &:=1-\mathrm{LER}_X(r)-\mathrm{LER}_Z(r)\\
    &=1-2\overline{\mathrm{LER}}(r).
\end{aligned}
\label{eq:experimental-ler-fidelity}
\end{equation}
We fit each code patch and logical basis separately and then average the fitted per-cycle logical error rates with equal weight to obtain $\epsilon_L$.

\begin{figure}[!htbp]
\centering
\includegraphics[width=1\linewidth]{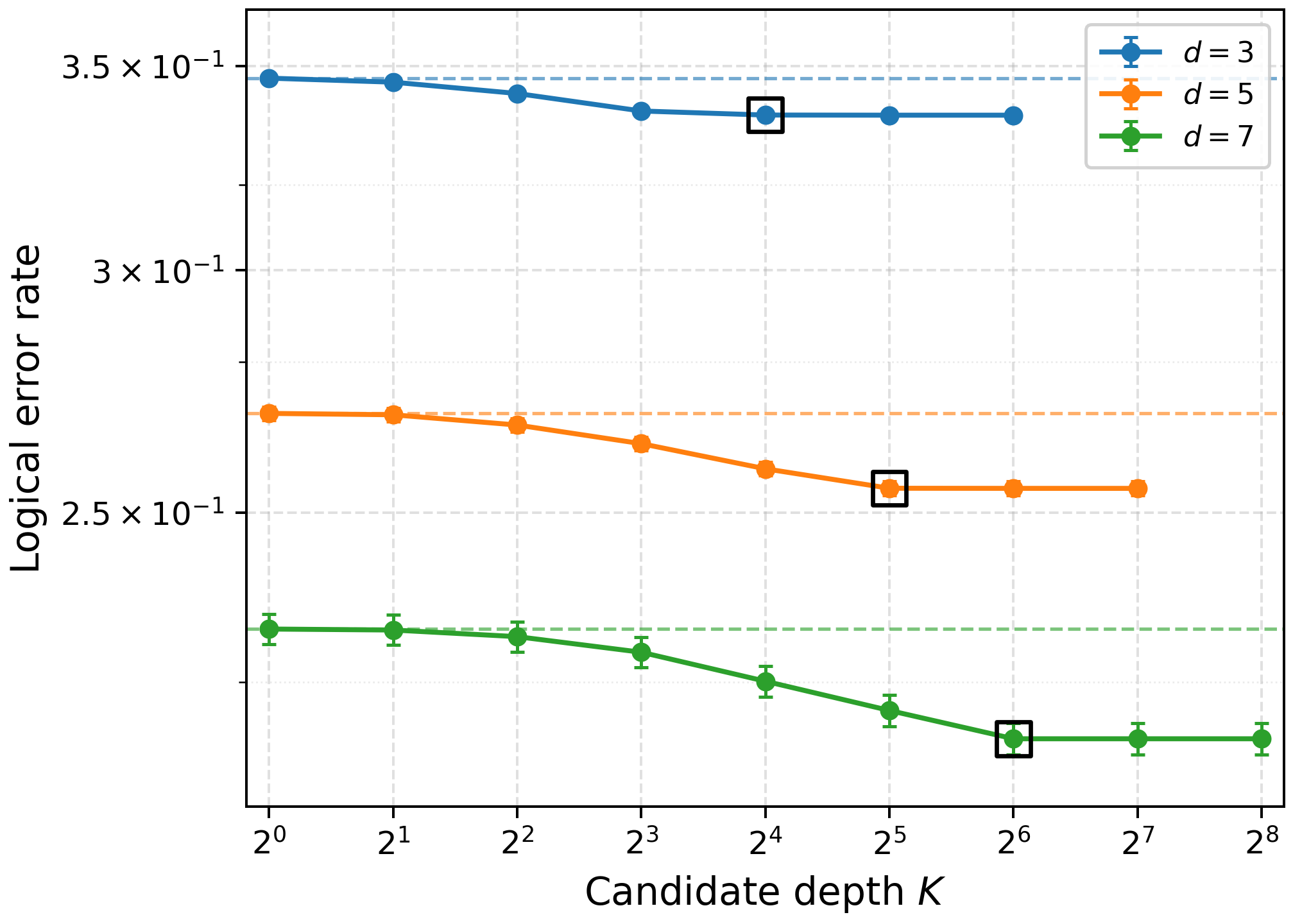}
\caption{
Candidate-depth scans of $D_{\mathrm{Diting}}^{(K)}$ on experimental data from Zuchongzhi~3.2 with a fixed number of QEC cycles, $r=40$. At each value of $K$, we report the basis-averaged $\overline{\mathrm{LER}}$, with each
memory-basis LER averaged over 9, 4, and 1 code
patches for $d=3$, $5$, and $7$, respectively. Each patch provides $5\times 10^4$ shots in each of the memory-$X$ and memory-$Z$ experiments, giving a total of $9\times 10^5$, $4\times 10^5$, and $1\times 10^5$ shots at the three distances. The saturation point is defined as the first scanned $K$ whose logical-error count, averaged over all code patches and both memory bases (i.e., per $5\times 10^4$-shot experiment), is at most one above the minimum observed averaged count. The same shots are used for all values of $K$ at a given distance.}
\label{fig:ksat_diting_nog_zuchongzhi}
\end{figure}

\begin{figure}[!htbp]
\centering
\includegraphics[width=1\linewidth]{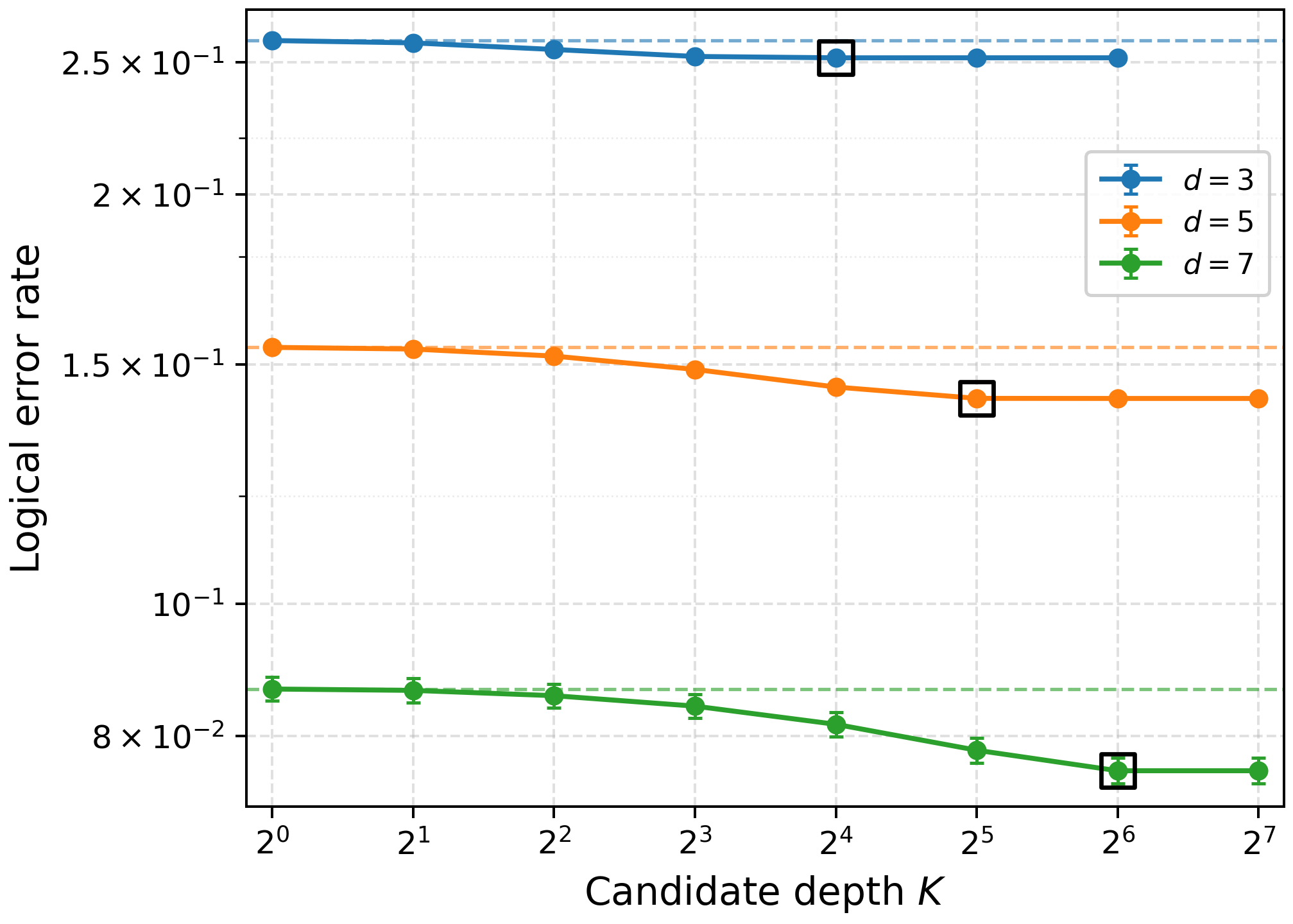}
\caption{
Candidate-depth scans of $D_{\mathrm{Diting}}^{(K)}$ on experimental data from Willow with a fixed number of QEC cycles, $r=50$. The patch configurations, shot statistics, and saturation-point definition are identical to those in Fig.~\ref{fig:ksat_diting_nog_zuchongzhi}.}
\label{fig:ksat_diting_nog_willow}
\end{figure}

Because the experimental datasets differ from the simulated data used in Sec.~\ref{sec:benchmark_m1_m5}, we separately determine the saturation depths of $D_{\mathrm{Diting}}^{(K)}$ on experimental data from Zuchongzhi~3.2 and Willow. The results are shown in Figs.~\ref{fig:ksat_diting_nog_zuchongzhi} and~\ref{fig:ksat_diting_nog_willow}. On Zuchongzhi~3.2 data at $r=40$ and on Willow data at $r=50$, the two scans yield the same saturation depths, $K_{\mathrm{sat}}=16$, $32$, and $64$ for $d=3$, $5$, and $7$, respectively. This agreement suggests that, for similar circuit structures at a given code distance, $K_{\mathrm{sat}}$ is relatively robust to the differences in noise conditions and $r$.

Our implementation of Libra follows the method described in Ref.~\cite{jones2024improved} and uses its ``degen'' mode, which achieved the highest decoding accuracy among the variants evaluated in that work. We implemented Libra on top of the correlated-matching decoder described in Ref.~\cite{he_experimental_2025}, rather than the correlated-matching implementation provided by \mbox{PyMatching}.

Ref.~\cite{jones2024improved} reports near-saturation at an ensemble size of approximately 60 for the simulated data considered there. For experimental data, however, the DEM used for decoding may not fully capture the underlying device noise which can exhibit additional complexity and temporal drift. We therefore expect that accuracy saturation may require larger ensembles in this setting: increasing the number of perturbed DEMs broadens the exploration of candidate error configurations and may partially mitigate the decoder's sensitivity to noise model mismatch.

Motivated by this consideration, we scan Libra's ensemble size on Zuchongzhi~3.2 experimental data at $r=19$ and $d=3,5,7$. As shown in Appendix~\ref{app:ensemble_size_libra}, our implementation exhibits practical saturation around $R=200$. Over the scanned ensemble sizes above 200 and up to 300, the maximum logical-fidelity gain relative to $R=200$ is below $10^{-3}$ at each tested distance. On Willow at $r=30$, the largest logical-fidelity gain over $R=200$ among the tested ensemble sizes up to $R=300$ was $1.10\times10^{-3}$.

As shown in Appendix~\ref{app:candidate_pool_size}, Diting's mean number of distinct candidates is well below the worst-case bound of $6K^2$, but can nevertheless exceed 200 for $d=5$ and $d=7$. This does not imply that Libra requires a numerically matched ensemble size: its ensemble size and Diting's distinct-candidate count characterize different search procedures, and increasing $R$ does not necessarily yield a corresponding improvement in decoding accuracy. Given the practical saturation observed in our ensemble-size scan, increasing $R$ to several thousand solely to match Diting's candidate count is therefore unwarranted. Comparing the two decoders at their respective saturation settings provides an appropriate basis for assessing their decoding accuracy without imposing equality between these different measures of search size. Hence, we use their respective empirically determined saturation settings, $K_{\mathrm{sat}}$ and $R=200$, to compare their decoding accuracy.

\begin{figure*}[!tb]
    \centering
    \includegraphics[width=1\linewidth]{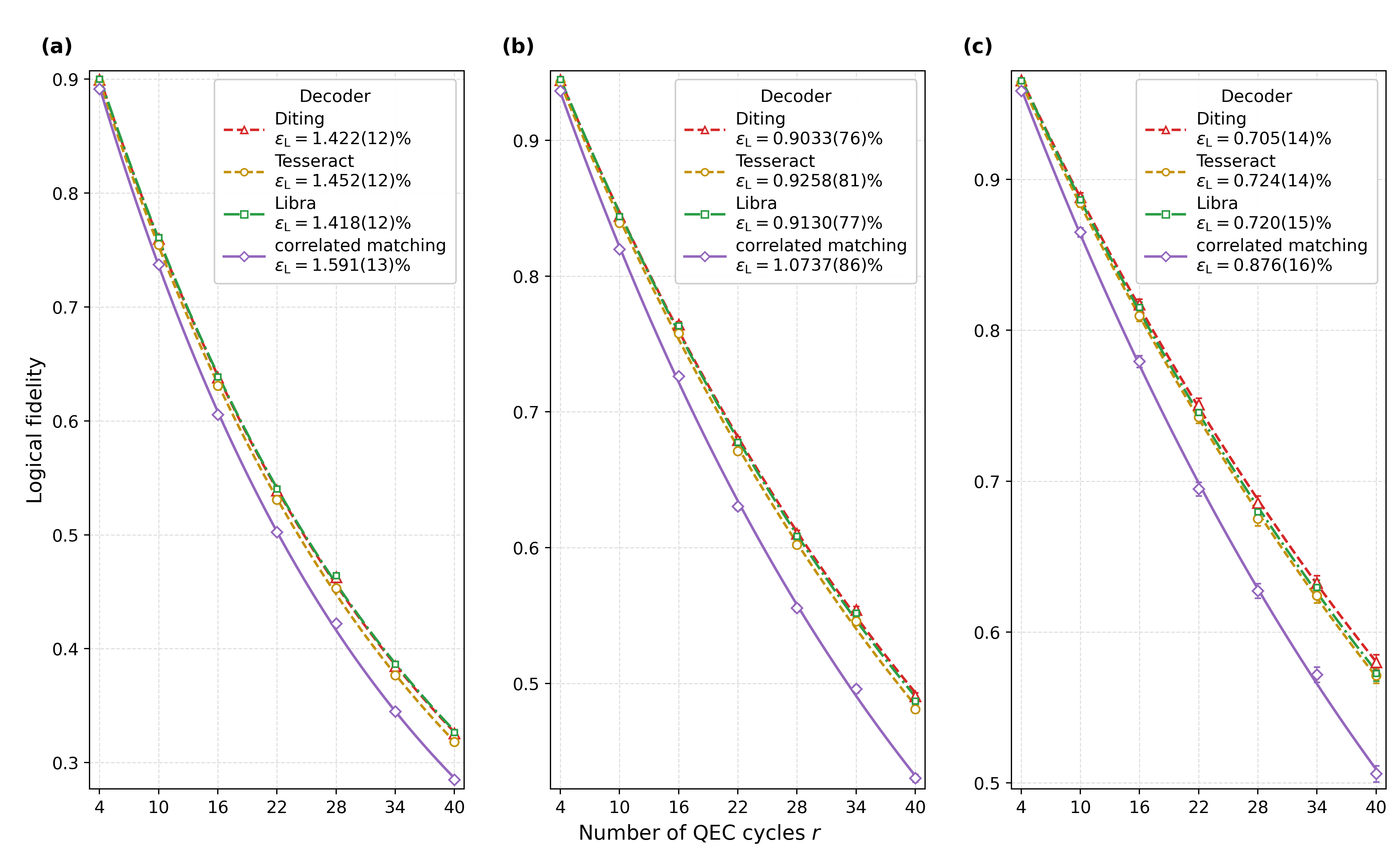}
    \caption{Logical fidelity of Diting, Tesseract, Libra, and correlated matching on experimental data from Zuchongzhi 3.2. Panels (a), (b), and (c) correspond to $d=3$, $5$, and $7$, respectively. The logical fidelity is calculated from the measured LERs as $F(r)=1-\mathrm{LER}_X(r)-\mathrm{LER}_Z(r)$. Diting uses candidate depths $K=16$, $32$, and $64$ at the three distances, respectively. Libra uses the ``degen'' mode with an ensemble size of $200$, $\sigma_1=\ln 2$, and $\sigma_2=\ln 4$. The gap threshold mechanism for triggering ensemble decoding is disabled, such that Libra applies ensemble decoding unconditionally to all shots. Tesseract uses 21 detector orderings, a detector-beam width of $20$, and a priority-queue limit of $10^6$, with beam climbing enabled. Under this configuration, no low-confidence decoding outcomes were observed for Tesseract among the evaluated shots. The markers show the measured logical fidelities, averaged over code patches and logical bases. To compute $\epsilon_L$, we fit each code patch and logical basis separately to $F(r)=a_F(1-2\epsilon_L)^r$, using unweighted linear regression of $\ln F(r)$ versus $r$. The mean rates reported in the legends are computed from these separate fits. The curves show the averages of the individual exponential fits. The uncertainty of each fitted rate is estimated from the fit residuals. The uncertainty of the mean is calculated from the individual uncertainties $\sigma_i$ as $\sqrt{\sum_i\sigma_i^2}/n$, where $n$ is the number of individual fits. Quoted uncertainties are one standard error and are given in parentheses. Error bars on the measured fidelities indicate approximate 95\% confidence intervals from binomial sampling. At each value of $r$, $\mathrm{LER}_X(r)$ and $\mathrm{LER}_Z(r)$ are each averaged over 9, 4, and 1 code patches for $d=3$, $5$, and $7$, respectively. Each patch provides $5\times10^{4}$ shots for each memory basis. All decoders are evaluated using the same experimental shots.}
    \label{fig:exp_accuracy_diting_tesseract_libra_on_zuchongzhi}
\end{figure*}

\begin{figure*}[!tb]
    \centering
    \includegraphics[width=1\linewidth]{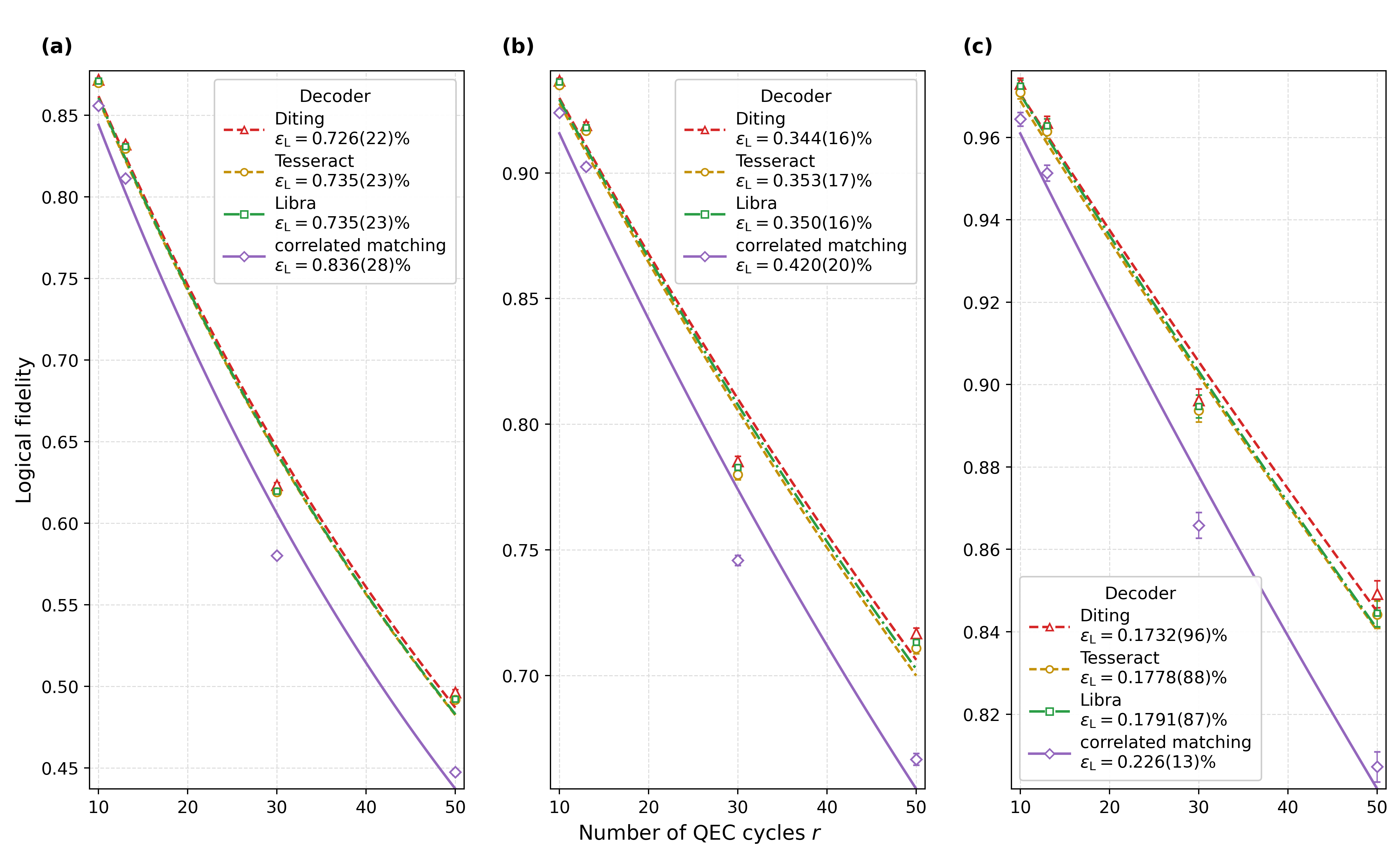}
    \caption{Logical fidelity of Diting, Tesseract, Libra, and correlated matching on experimental data from Willow. (a), (b), and (c) correspond to $d=3$, $5$, and $7$, respectively. Other details are identical to those in Fig.~\ref{fig:exp_accuracy_diting_tesseract_libra_on_zuchongzhi}. No low-confidence decoding outcomes were observed for Tesseract among the evaluated shots.}
    \label{fig:exp_accuracy_diting_tesseract_libra_on_willow}
\end{figure*}

Figs.~\ref{fig:exp_accuracy_diting_tesseract_libra_on_zuchongzhi} and~\ref{fig:exp_accuracy_diting_tesseract_libra_on_willow} compare the logical fidelities $F(r)=1-\mathrm{LER}_X(r)-\mathrm{LER}_Z(r)$ obtained with Diting, original correlated matching, Tesseract, and Libra in its ``degen'' mode. Compared with original correlated matching, Diting substantially reduces the mean fitted per-cycle logical error rate $\epsilon_L$ on both datasets. Table~\ref{tab:experimental_decoder_accuracy} summarizes the $\epsilon_L$s and the relative reductions achieved by Diting against the three baseline decoders.

\begin{table*}[!tbp]
\centering
\caption{Mean fitted per-cycle logical error rate and relative reductions achieved by Diting on experimental data from Zuchongzhi~3.2 and Willow. Quoted uncertainties in the error rates are one standard error. Relative reductions are point estimates calculated from the unrounded mean fitted rates as $100\%\times(\epsilon_{L,\mathrm{baseline}}-\epsilon_{L,\mathrm{Diting}})/\epsilon_{L,\mathrm{baseline}}$. Negative values indicate a higher error rate for Diting. CM denotes original correlated matching, and Libra denotes our implementation in its ``degen'' mode.}
\label{tab:experimental_decoder_accuracy}
\small
\setlength{\tabcolsep}{10pt}
\begin{tabular}{lcrrrrrrr}
\hline\hline
Dataset & $d$ & \multicolumn{4}{c}{Mean logical error per cycle $\epsilon_L$ (\%)} & \multicolumn{3}{c}{Relative reduction by Diting (\%)} \\
\cline{3-6}\cline{7-9}
 & & Diting & Libra & Tesseract & CM & vs.\ Libra & vs.\ Tesseract & vs.\ CM \\
\hline
Zuchongzhi 3.2 & 3 & 1.422(12) & 1.418(12) & 1.452(12) & 1.591(13) & $-0.31$ & 2.02 & 10.60 \\
 & 5 & 0.9033(76) & 0.9130(77) & 0.9258(81) & 1.0737(86) & 1.06 & 2.43 & 15.87 \\
 & 7 & 0.705(14) & 0.720(15) & 0.724(14) & 0.876(16) & 2.03 & 2.63 & 19.47 \\
\hline
Willow & 3 & 0.726(22) & 0.735(23) & 0.735(23) & 0.836(28) & 1.20 & 1.19 & 13.15 \\
 & 5 & 0.344(16) & 0.350(16) & 0.353(17) & 0.420(20) & 1.60 & 2.39 & 17.96 \\
 & 7 & 0.1732(96) & 0.1791(87) & 0.1778(88) & 0.226(13) & 3.31 & 2.60 & 23.28 \\
\hline\hline
\end{tabular}
\end{table*}

Diting also achieves lower mean fitted per-cycle logical error rates than Tesseract at all tested code distances on both datasets. Compared with our implementation of Libra in ``degen'' mode, Diting yields a slightly higher $\epsilon_L$ at $d=3$ on Zuchongzhi 3.2, but lower values at $d=5$ and $d=7$. On Willow, Diting yields lower $\epsilon_L$ than Libra at all tested distances.

\begin{figure*}[!tbp]
    \centering
    \includegraphics[width=\linewidth]{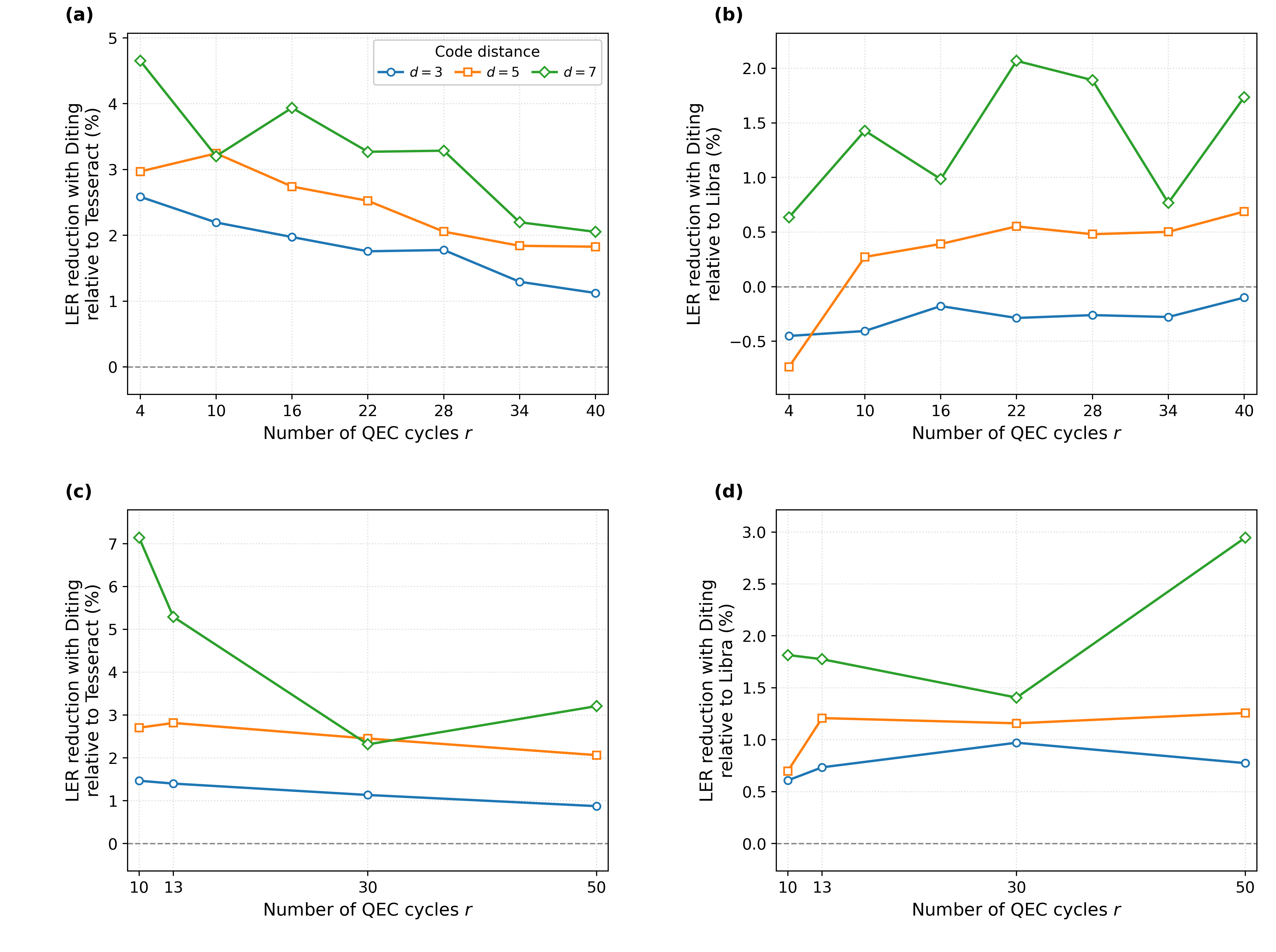}
    \caption{Relative reduction in the basis-averaged LER achieved by Diting on experimental data from Zuchongzhi~3.2 and Willow. The LER for each memory basis is averaged over the code patches before averaging the two bases. The reduction is defined as $100\%\times (\overline{\mathrm{LER}}_{\mathrm{baseline}} -\overline{\mathrm{LER}}_{\mathrm{Diting}})/\overline{\mathrm{LER}}_{\mathrm{baseline}}$, with Tesseract or Libra as the baseline. Positive and negative values indicate lower and higher LERs for Diting, respectively.  (a) Diting vs Tesseract on Zuchongzhi 3.2 data. (b) Diting vs Libra on Zuchongzhi 3.2 data. (c) Diting vs Tesseract on Willow data. (d) Diting vs Libra on Willow data.} \label{fig:relative_reduction_zuchongzhi}
\end{figure*}

To show the smaller differences that are difficult to resolve in these fidelity plots, we calculate the relative LER reduction of Diting with respect to Tesseract and Libra at each cycle count. The results in Fig.~\ref{fig:relative_reduction_zuchongzhi} show that these relative gains generally become more pronounced as the code distance grows.

\begin{figure*}[!tbp] 
    \centering
    \includegraphics[width=0.9\linewidth]{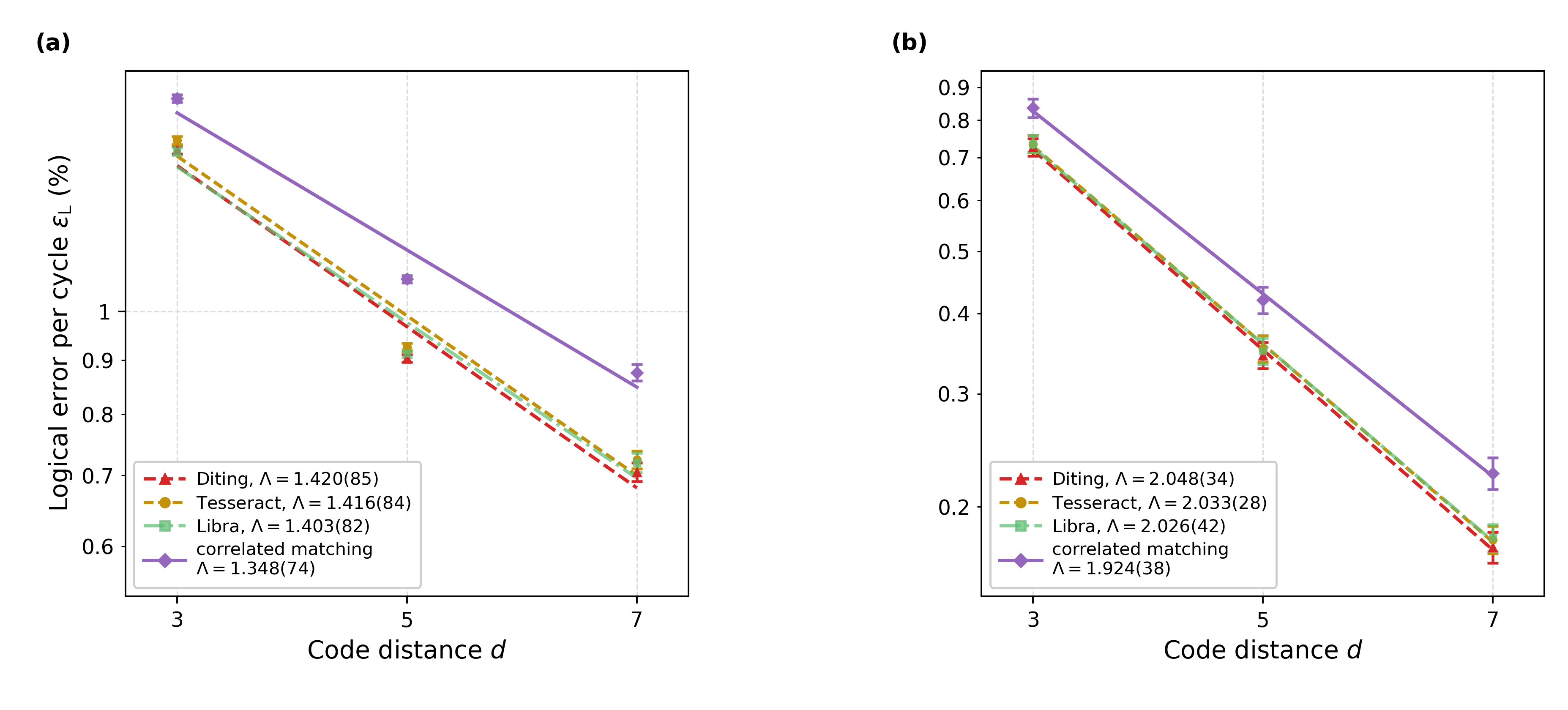}
    \caption{Logical error per cycle and error-suppression factor of Diting, Tesseract, Libra, and correlated matching. Each point shows the mean logical error per cycle $\epsilon_L$ at code distance $d=3$, $5$, or $7$. The means are computed from the separate $\epsilon_L$ fits for each code patch and logical basis in Figs.~\ref{fig:exp_accuracy_diting_tesseract_libra_on_zuchongzhi} and~\ref{fig:exp_accuracy_diting_tesseract_libra_on_willow}. The lines are equal-weight fits to $\epsilon_L=a\Lambda^{-(d+1)/2}$. We obtain $\Lambda$ by linear regression of $\ln\epsilon_L$ versus $(d+1)/2$. The fitted slope is $m=-\ln\Lambda$, and its uncertainty $\delta m$ gives $\delta\Lambda=\Lambda\,\delta m$. Here, $\delta m$ is the standard error estimated from the regression residuals. Quoted uncertainties in $\Lambda$ are one standard error and are given in parentheses. Error bars indicate one standard error, $\epsilon_L\pm\mathrm{se}(\epsilon_L)$, where the uncertainty in each mean rate is calculated from the individual fit uncertainties. The code patches are treated as fixed, and the error bars are not used to weight the fits for $\Lambda$. Panels (a) and (b) show experimental results from Zuchongzhi 3.2 and Willow, respectively.}
    \label{fig:lambda_zuchongzhi_willow}
\end{figure*}

Fig.~\ref{fig:lambda_zuchongzhi_willow} shows the suppression factor $\Lambda$ obtained from Fig~\ref{fig:exp_accuracy_diting_tesseract_libra_on_zuchongzhi} and Fig.~\ref{fig:exp_accuracy_diting_tesseract_libra_on_willow}. On both the Zuchongzhi 3.2 and Willow data, Diting achieves a larger $\Lambda$ than Tesseract and Libra.

\section{Conditional Scalability comparison}
\label{sec:scalability}

We compare ideal-parallel decoding time and peak memory. 

Let $V=\Theta(d^2r)$ denote the spacetime volume of a decoding instance. We consider $D_{\mathrm{Diting}}^{(K)}$ with fixed candidate depth $K$, a fixed number $L$ of logical observables, and fixed SPC parameters. Libra's ensemble size $R$ is also fixed. The ideal-parallel schedule executes mutually independent matchings concurrently after their prerequisites have completed. Appendix~\ref{app:scalability} gives the scheduling assumptions and derivations.

For the source--target construction considered here, the number of
paired candidates satisfies
\begin{equation}
    C=\left|\mathcal{C}_2^{(K)}\right|
    \leq 2^L(1+2^L)K^2.
    \label{eq:diting-candidate-count}
\end{equation}
Thus $C\leq6K^2$ in the single-logical-observable memory experiments.
For each paired candidate $c=(m_X,m_Z)$, Diting performs recovery matching to return an error configuration $E(c)$
in the original DEM. Identical recovered configurations are
deduplicated to form $\mathcal{C}_3^{(K)}$. Hence, $|\mathcal{C}_3^{(K)}|\leq C$.

Let $T_{\mathrm{rec}}(V)$ include graph construction, recovery
matching, logical-class assignment, and scoring using the original DEM. Let $T_{\mathrm{syn}}(V)$ be the
time to process one candidate in $\mathcal{C}_3^{(K)}$ against one logical-class representative during matching synthesis, and let $T_{\mathrm{SPC}}(V)$ be the final SPC aggregation time per class. Including deduplication and a fixed number of synthesis passes, a conservative serial post-processing bound is
\begin{equation}
\begin{aligned}
    T_{\mathrm{post}}=O\!\Bigl(&C T_{\mathrm{rec}}(V)
       +2^L C T_{\mathrm{syn}}(V)\\
       &{}+2^L T_{\mathrm{SPC}}(V)\Bigr).
\end{aligned}
\label{eq:diting-post}
\end{equation}
As shown in Appendix~\ref{app:scalability}, the recovery matching of a single candidate has a worst-case upper bound of $T_{\mathrm{rec}}^{\mathrm{worst}}(V)=O(V^4)$, while matching synthesis and fixed-budget SPC aggregation admit $O(V\log(2+V))$ time bounds. With fixed $C$ and $L$, Eq.~\eqref{eq:diting-post} therefore gives
$T_{\mathrm{post}}^{\mathrm{worst}}=O(V^4)$. The same post-processing bound holds for Libra at fixed $R$. Besides, reweighting, deduplication, and parallel candidate collection contribute at most $O(V\log(2+V))$ time. Combining these costs with the Sparse-Blossom worst-case bound~\cite{higgott2025sparse} for linear-size graphs and a fixed number of sequential matching stages gives the conservative ideal-parallel bounds
\begin{equation}
    T_{\mathrm{Diting,parallel}}^{\mathrm{worst}}=O(V^4),
    \label{eq:diting_worst_case}
\end{equation}
and
\begin{equation}
    T_{\mathrm{Libra,parallel}}^{\mathrm{worst}}=O(V^4).
    \label{eq:libra_worst_case}
\end{equation}
These are upper bounds rather than predictions of measured runtime.

An empirical matching-cost model follows from the Sparse-Blossom benchmarks~\cite{higgott2025sparse}. Along $r=\Theta(d)$, their
per-cycle exponents $\alpha\simeq1.17\text{--}1.20$ correspond to
$\eta=(1+2\alpha)/3\simeq1.11\text{--}1.13$ for total matching
time versus $V$. Appendix~\ref{app:scalability} analyzes a local-component
model for post-processing: recovery matching acts on locally
connected subsets of the selected edges, while matching synthesis
and fixed-budget SPC aggregation admit near-linear implementations.
In this model, post-processing and parallel candidate collection
grow no faster than the main matching stages. Extending the
matching-cost model to these stages therefore gives
\begin{equation}
    T_{\mathrm{Diting,parallel}}^{\mathrm{model}}=O(V^\eta),
    \label{eq:diting_inferred_time}
\end{equation}
and
\begin{equation}
    T_{\mathrm{Libra,parallel}}^{\mathrm{model}}=O(V^\eta).
    \label{eq:libra_inferred_time}
\end{equation}

With sparse storage, the peak memory is linear in $V$ per active matching task. Full masking-trial parallelism gives Diting a conservative $O(V^2)$ peak-memory bound. Fixed concurrency reduces this bound to $O(V)$ by executing trials in successive batches. Libra has an $O(V)$ bound at fixed $R$.

For Tesseract, uncapped search has an exponentially large hypothesis space, whereas fixed search and attempt budgets admit a polynomial cost model when processing each search node has polynomial cost. A separate finite-range fit to the optimized surface-code measurements at $d\in\{7,9,11\}$ in Ref.~\cite{grbic2026accelerating} gives, conditionally on
$r=\Theta(d)$,
\begin{equation}
    T_{\mathrm{Tess}}^{\mathrm{fit}}\propto V^\beta,
    \qquad \beta\simeq1.95\text{--}2.46.
    \label{eq:tesseract_fit_time}
\end{equation}
Its comparison with the ideal-parallel models above concerns scaling trends under the stated assumptions and does not determine absolute decoding latency.

\section{Conclusions}
\label{conclusions}

We have introduced Diting, a high-accuracy correlated matching decoder for surface codes that generates candidates deterministically without stochastically perturbing the original DEM. Diting combines single-matched-edge masking, bidirectional reweighting, source- and target-side complementary matching, matching synthesis, and SPC logical-class aggregation. Together, these mechanisms broaden the candidate pool and incorporate contributions from multiple error configurations into the logical-class decision.

Our benchmarks show that the accuracy gains from increasing the candidate depth saturate at finite values of $K$, while bidirectional reweighting and complementary matching become more beneficial as the code distance increases. On experimental data for rotated surface codes from Zuchongzhi~3.2 and Willow, Diting achieves substantially lower logical error rates (LERs) than original correlated matching at all tested code distances. Diting also yields lower LERs than Tesseract at all tested code distances on both datasets. Compared with our implementation of Libra in its ``degen'' mode, Diting yields slightly higher LERs at $d=3$ on Zuchongzhi~3.2, but generally lower LERs at $d=5$ and $d=7$. On Willow, Diting achieves lower LERs than Libra at all tested code distances. The relative improvement over Libra increases with $d$ on both datasets within the tested range.

For fixed candidate depth, logical-observable count, and SPC
parameters, Diting admits a conservative ideal-parallel
worst-case time bound of $O(V^4)$, matching that of Libra
at fixed ensemble size $R$. Under full masking-trial
parallelism, Diting has a worst-case peak-memory bound
of $O(V^2)$, where $V=\Theta(d^2r)$. Along $r=\Theta(d)$, the stated matching-cost and local-component assumptions give Diting and Libra, at fixed ensemble size, the same modeled ideal-parallel scaling $O(V^\eta)$, with $\eta\simeq1.11\text{--}1.13$. This exponent is lower than those obtained from the finite-range fits to optimized Tesseract timings, although the comparison concerns scaling trends and does not establish an absolute decoding-latency advantage.

\begin{acknowledgments}
This research was supported by the Quantum Science and Technology–National  Science and Technology Major Project (2021ZD0300200).
\end{acknowledgments}


\appendix

\section{Observable-Augmented Graph for Complementary Matching}
\label{app:complementary-augmented-z}

\begin{figure*}[t]
    \centering
    \includegraphics[width=\textwidth]{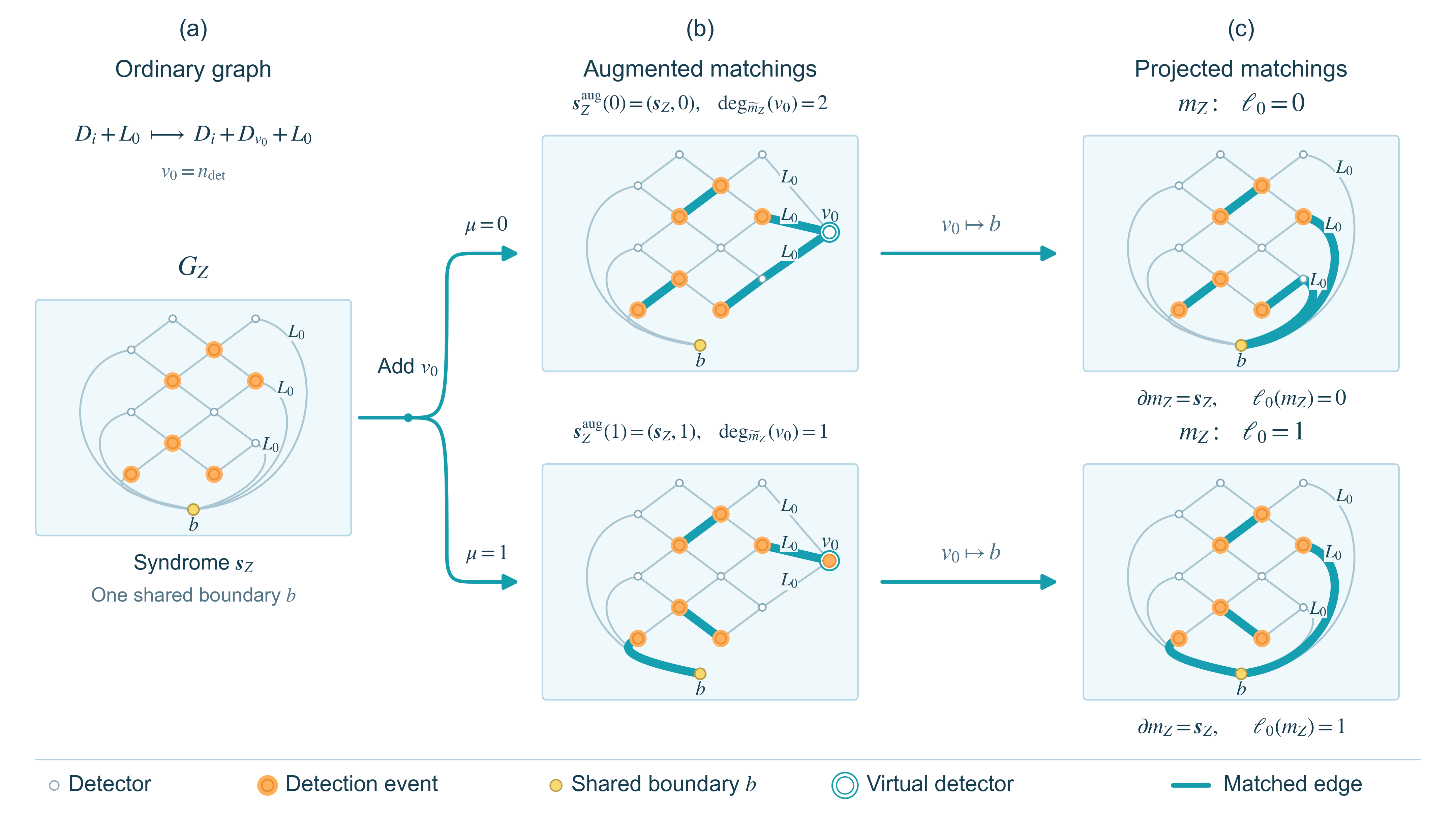}
    \caption{
    Observable-augmented graph for complementary matching.
    (a) Ordinary $Z$ graph with a shared boundary $b$.
    (b) Boundary edges carrying $L_0$ are redirected to a virtual
    detector $v_0$, whose syndrome bit $\mu$ fixes the logical class.
    (c) Projecting the selected edges back to $b$ preserves the
    syndrome $\boldsymbol{s}_Z$ and yields $\ell_0(m_Z)=\mu$.
    }
    \label{fig:observable-augmented-complementary-matching}
\end{figure*}

This appendix describes the observable-augmented graph used for source- and target-side complementary matching in Sec.~\ref{sec:source-target-complementary-matching}. The construction, which is shown in Fig.~\ref{fig:observable-augmented-complementary-matching}, follows the observable-to-detector approach used in the \texttt{magic-state-cultivation} repository~\cite{cultivation_code} and allows low-weight matchings to be generated separately for each tracked logical-observable class.

\subsection{Augmenting the $Z$ graph}
\label{app:augmenting-z-graph}

Let the ordinary $Z$ matching graph be constructed from a flattened graphlike DEM with $n_{\mathrm{det}}$ detectors and $L$ tracked logical observables. The construction below assumes that every error mechanism in the DEM with a nonzero tracked logical label contains one detector and one tracked logical observable.

Diting appends one virtual detector for each tracked observable, with index
\begin{equation}
    v_k=n_{\mathrm{det}}+k,
    \qquad k=0,\ldots,L-1.
    \label{eq:virtual-observable-detectors}
\end{equation}
These auxiliary detectors encode logical parities as additional matching-syndrome constraints.

For an error mechanism containing detector $D_i$ and logical observable $L_k$, the DEM targets are rewritten as
\begin{equation}
    D_i+L_k
    \;\longmapsto\;
    D_i+D_{v_k}+L_k.
    \label{eq:single-detector-observable-augmentation}
\end{equation}
The error mechanism probability and logical label are preserved. Error mechanisms without tracked logical labels are left unchanged.
The resulting DEM defines the augmented graph
$G_Z^{\mathrm{aug}}$. An original boundary edge carrying
$L_k$ now connects its physical detector to the virtual
detector $v_k$.

\subsection{Forcing a logical class}
\label{app:forcing-logical-class}

For a requested logical class
$\boldsymbol{\mu}\in\{0,1\}^{L}$, the augmented syndrome is
\begin{equation}
    \boldsymbol{s}_Z^{\mathrm{aug}}(\boldsymbol{\mu})
    =(\boldsymbol{s}_Z,\boldsymbol{\mu}).
    \label{eq:app-augmented-z-syndrome}
\end{equation}
Diting applies the single-matched-edge masking procedure of
Sec.~\ref{sec:single-matched-edge_masking} to
$G_Z^{\mathrm{aug}}$, keeping this augmented syndrome fixed
throughout the initial and masked matching trials.

Each resulting augmented matching $\widetilde m_Z$ is
projected back to a matching $m_Z$ on the ordinary $Z$ graph.
An edge between a physical detector and a virtual detector
is mapped back to its corresponding boundary edge while
preserving its logical-observable labels; edges between
physical detectors are unchanged.
The logical-observable vector is then recomputed from the
ordinary graph's edge labels.

Under the assumptions above, the projection preserves
the physical syndrome, while the selected-edge parity at
each virtual detector equals the corresponding logical
parity:
\begin{equation}
\begin{aligned}
    \partial m_Z&=\boldsymbol{s}_Z,\\
    \ell_k(m_Z)
    &=\deg_{\widetilde m_Z}(v_k)\bmod 2
      =\mu_k.
\end{aligned}
\label{eq:app-augmented-class-parity}
\end{equation}
Here $\deg_{\widetilde m_Z}(v_k)$ counts the selected edges
incident on $v_k$, and $\ell_k(m_Z)$ denotes the $k$th
logical-observable parity. Thus fixing the virtual-detector
syndrome enforces the requested logical class.

For source-side complementary matching, this procedure is
applied to $G_Z^{\mathrm{aug}}$. In the single-logical-observable
setting, the two class choices yield the source matching
sets defined in Eq.~\eqref{eq:complementary_source_set}.
For target-side complementary matching, the same procedure
is applied to $G_Z^{\mathrm{aug}}[m_X]$, whose edge weights
are conditionally reweighted using the selected $X$ matching
$m_X$.

The projected matchings are used in the subsequent
candidate-generation steps or passed to recovery matching
on the edge decomposition graph. Recovered error
configurations are scored using the original DEM
probabilities and aggregated by logical class.

\section{The size of the candidate pool $\mathcal{C}_3^{(K)}$}
\label{app:candidate_pool_size}

\begin{figure}[!htb]
\centering
\includegraphics[width=1\linewidth]{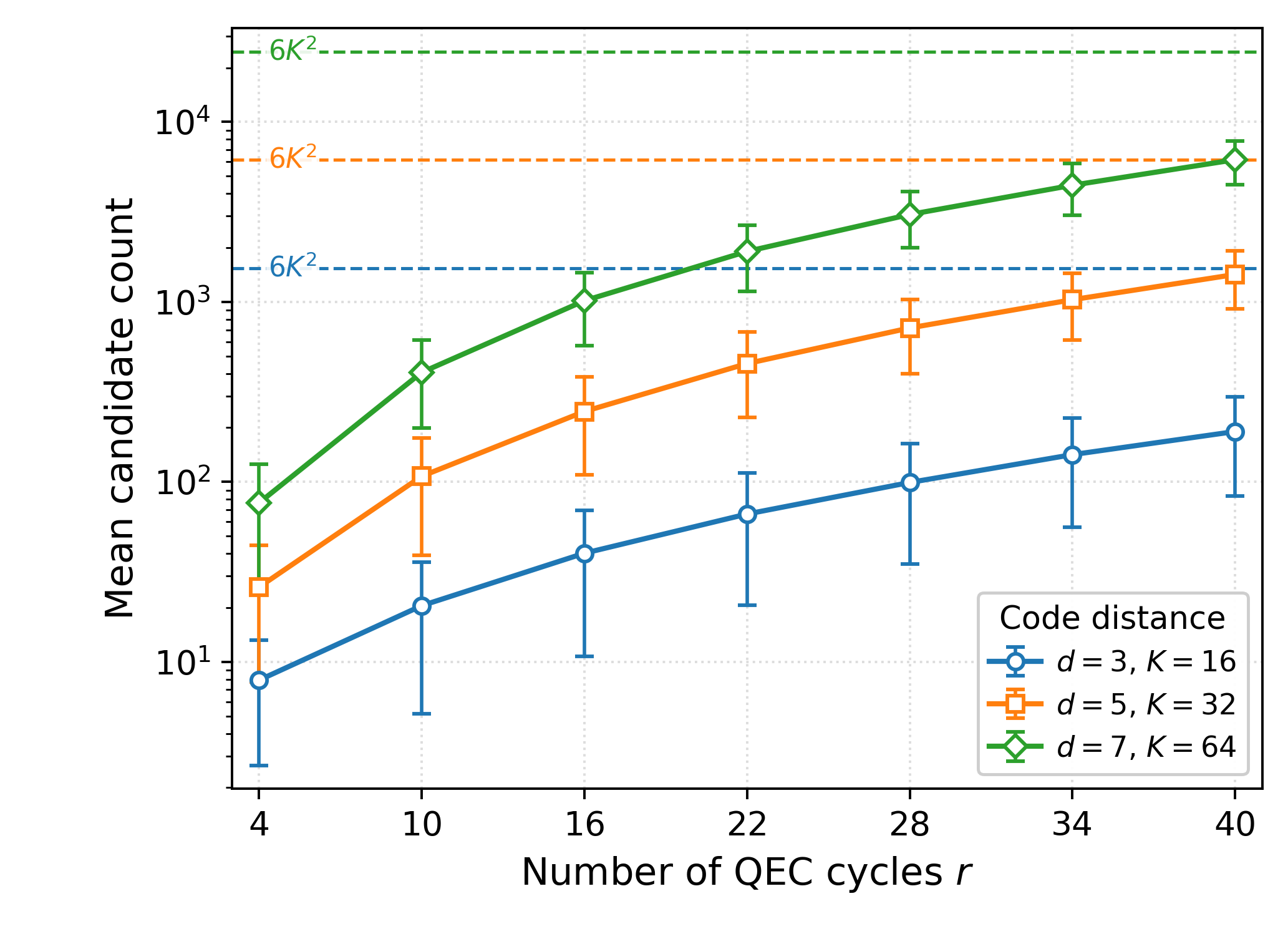}
\caption{
Mean size of the final candidate pool $\mathcal{C}_3^{(K)}$ of $D_{\mathrm{Diting}}^{(K)}$ on experimental data from Zuchongzhi~3.2. At each distance the plotted value is the shot-weighted mean over both memory bases and over 9, 4, and 1 code patches for $d=3$, $5$, and $7$, respectively. Each patch provides $5\times 10^4$ shots in each of the memory-$X$ and memory-$Z$ experiments, giving a total of $9\times 10^5$, $4\times 10^5$, and $1\times 10^5$ shots at the three distances. Each dashed horizontal line marks $6K^2$ in the color of the corresponding series. Error bars show the standard deviation of the candidate counts for all shots, including variation among the observed patches and memory bases. They describe shot-to-shot spread, not the uncertainty of the plotted mean.
}
\label{fig:candidate_count_exp}
\end{figure}

The bound~\eqref{eq:m4-cpl-candidate-bound} is only a worst-case estimate of $\lvert\mathcal{C}_3^{(K)}\rvert$. Figure~\ref{fig:candidate_count_exp} reports the measured size of this pool for $D_{\mathrm{Diting}}^{(K)}$ on experimental data from Zuchongzhi~3.2, using the $K$ obtained from Sec.~\ref{sec:benchmark-final-accuracy}, namely, $K=16$, $32$, and $64$ for $d=3$, $5$ and $7$, respectively. Over the scanned range, every mean remains far below the corresponding $6K^2$ reference.

\section{The ensemble size of Libra}
\label{app:ensemble_size_libra}

Ref.~\cite{jones2024improved} reports that Libra approaches saturation at an ensemble size of approximately 60 in the simulated surface-code experiments considered there. The study also reports that Libra's performance is insensitive to the code distance $d$ and the number of syndrome rounds $r$. The results in Figs.~5--12 of that work further suggest that the ensemble size required for practical saturation depends only weakly on $d$ and $r$ over the parameter range studied. Motivated by these observations, we select the ensemble size for our comparisons on the Zuchongzhi~3.2 and Willow experimental data by scanning it at intermediate cycle counts of $r=19$ and $r=30$, respectively, for $d=3$, $5$, and $7$, rather than repeating the scan at every cycle count.

\begin{figure}[!htbp]
    \centering
    \includegraphics[width=\linewidth]{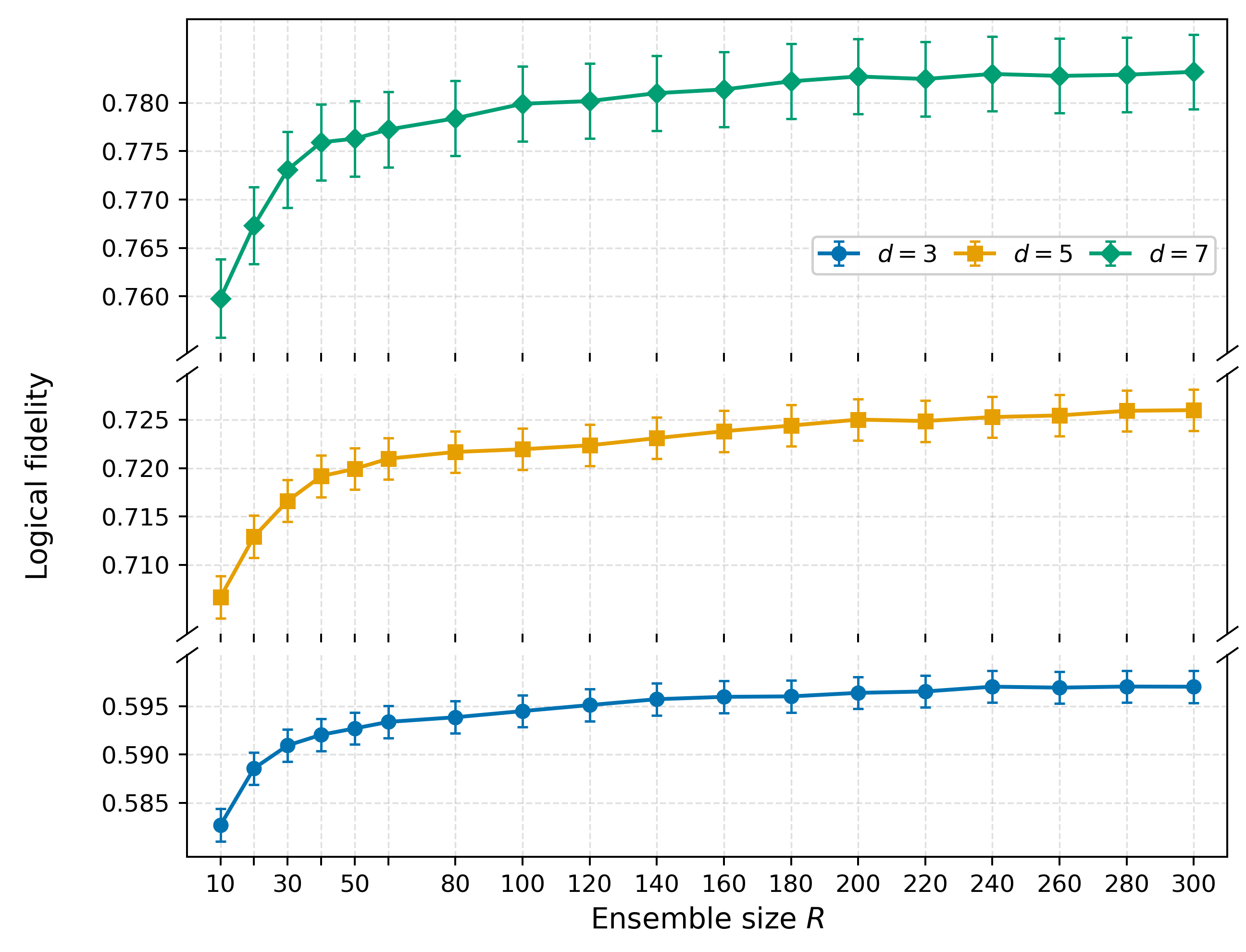}
    \caption{
    Logical fidelity of Libra on experimental data from Zuchongzhi~3.2 at $r=19$, as a function of ensemble size. Libra is run in its ``degen'' mode with $\sigma_1=\ln 2$ and $\sigma_2=\ln 4$, and only the ensemble size is varied. The fidelity is $F=1-\mathrm{LER}_X-\mathrm{LER}_Z$, where each basis LER is the unweighted mean over 9, 4, and 1 code patches at $d=3$, $5$, and $7$, respectively. Each patch provides $5\times10^{4}$ shots in each memory basis.}
    \label{fig:libra_ensemble_size_sat}
\end{figure}

\begin{figure}[!htbp]
    \centering
    \includegraphics[width=\linewidth]{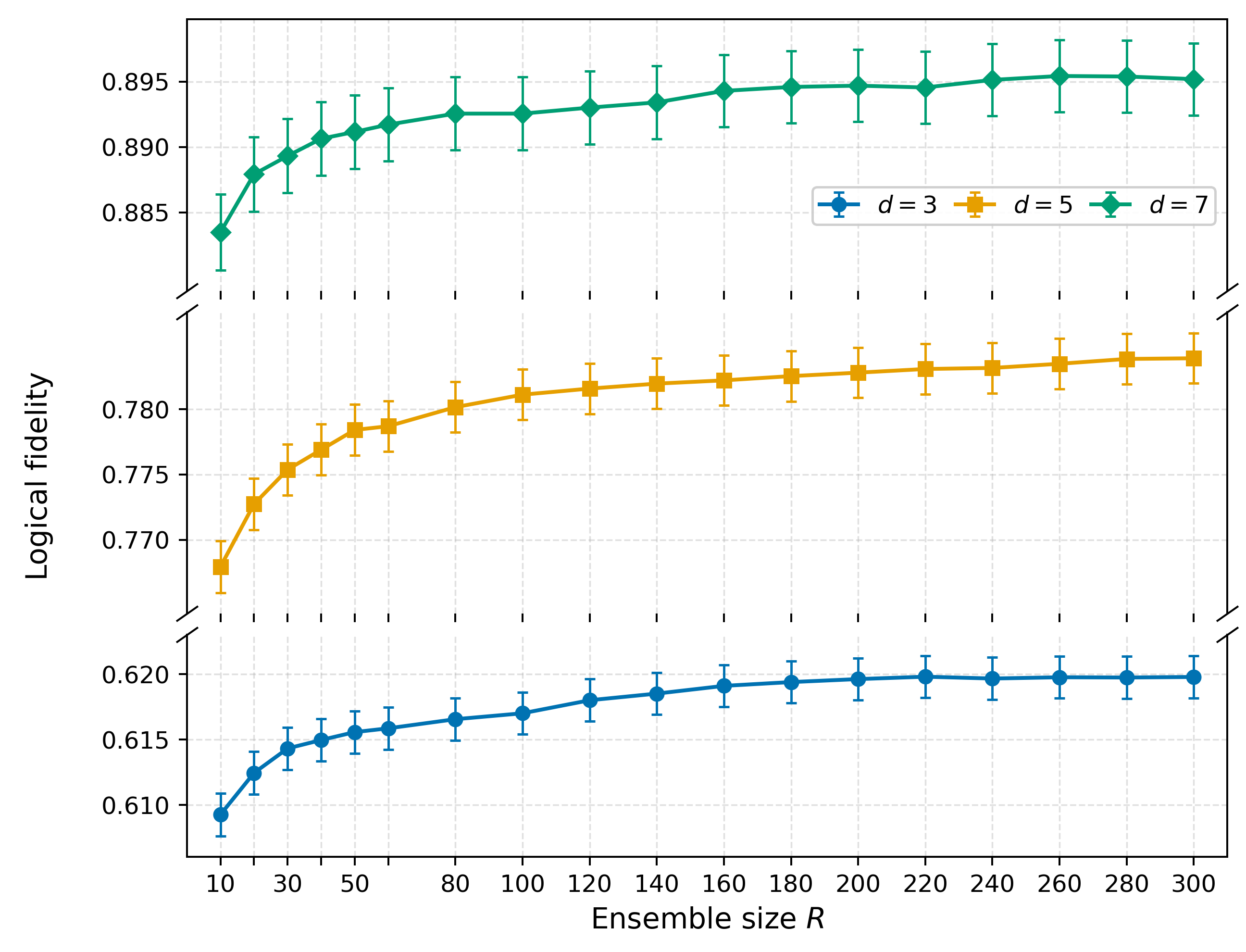}
    \caption{
    Logical fidelity of Libra on experimental data from Willow at $r=30$, as a function of ensemble size. Other details are identical to those in Fig.~\ref{fig:libra_ensemble_size_sat}.}
    \label{fig:libra_ensemble_size_sat_willow}
\end{figure}

Figures~\ref{fig:libra_ensemble_size_sat} and~\ref{fig:libra_ensemble_size_sat_willow} show logical fidelity versus ensemble size for Zuchongzhi 3.2 and Willow, respectively, using the same experimental shots at each size within each dataset. Most of the improvement occurs at ensemble sizes up to 200. For $d=3$, $5$, and $7$, increasing the ensemble size from 10 to 200 raises fidelity by $1.37\times10^{-2}$, $1.83\times10^{-2}$, and $2.29\times10^{-2}$ on Zuchongzhi 3.2, and by $1.04\times10^{-2}$, $1.49\times10^{-2}$, and $1.12\times10^{-2}$ on Willow at $r=30$, respectively.

Further increases up to 300 yield maximum additional gains of $6.53\times10^{-4}$, $9.75\times10^{-4}$, and $4.80\times10^{-4}$ on Zuchongzhi 3.2, and $1.82\times10^{-4}$, $1.10\times10^{-3}$, and $7.40\times10^{-4}$ on Willow, for $d=3$, $5$, and $7$, respectively. Beyond 200, fidelity also exhibits small fluctuations and does not always increase monotonically with ensemble size. We therefore adopt an ensemble size of 200 as a practical saturation point within the scanned range and use it for the Libra comparisons in this work.

\section{Conditional Scalability Analysis}
\label{app:scalability}

\subsection{Instance size and parallel schedule}

For the local surface-code circuits considered here,
$V=\Theta(d^2r)$. The numbers of original-DEM error mechanisms, matching-graph vertices, and matching-graph edges satisfy
\begin{equation}
    H=\Theta(V),\qquad n=\Theta(V),\qquad m=\Theta(V).
    \label{eq:scalability-sizes}
\end{equation}
The number of detectors triggered by each error mechanism and the physical detector incidence counts are bounded; a fixed number of virtual detectors adds $O(V)$ incidences. Thus reweighting takes $O(V)$ time and memory. Resident DEM and graph storage is included, while their one-time construction is excluded from per-shot time. All candidate, ensemble, synthesis-pass, and SPC budgets are fixed as in Sec.~\ref{sec:scalability}.

Write $A=2^L$. For the source--target construction considered here, with the tracked observables on the $Z$ graph, the forward chain contributes at most $K$ distinct $X$ matchings, while the backward chain contributes at most $AK$. Each such $X$ matching supplies at most $K$ target matchings in each of the $A$ logical classes. Hence
\begin{equation}
\begin{aligned}
    C_X=|\mathcal{M}_X^{(K)}|&\leq(1+A)K,\\
    C=|\mathcal{C}_2^{(K)}|&\leq AKC_X\leq A(1+A)K^2.
\end{aligned}
\label{eq:diting-candidate-count-scalability}
\end{equation}
The retained pool sizes are therefore bounded independently of $V$. However, masking trials that yield duplicate results still require matching, and each initial matching can have $O(V)$ eligible trial edges. Candidate generation and conditional reweighting form a fixed number of dependency stages, with independent matching trials executed concurrently within each stage. Each individual matching remains sequential.

To preserve deterministic candidate order, treat the unmasked matching as result zero, canonicalize each trial result, and merge adjacent blocks in a balanced tree, keeping the first $K$ distinct matchings per block. This truncation is exact because each discarded matching already has $K$ distinct predecessors in its block. Canonicalization takes $O(V\log(2+V))$ time per result; each merge takes $O(V)$ at fixed $K$, and the tree has $O(\log(2+V))$ depth. Thus
\begin{equation}
    T_{\mathrm{collect}}=O\!\left(V\log(2+V)\right).
    \label{eq:parallel-collection}
\end{equation}

\subsection{Recovery matching}

For a paired candidate $c$, let $\nu_c=|m_X(c)|+|m_Z(c)|=O(V)$ denote the total number of matched edges in the $X$- and $Z$-graph matchings. In our implementations of Diting and Libra, the edge decomposition graph used by the recovery matching has one vertex per matched edge in $\nu_c$. Vertices are adjacent only when their edge-like error mechanisms combine into an original-DEM error mechanism; boundary edges represent unpaired error mechanisms~\cite{shutty2026efficient}. 

For the local DEMs considered here, the number of compatible error mechanisms associated with each matched edge is bounded independently of $V$. Let $n_{\mathrm{dec}}$ and $m_{\mathrm{dec}}$ denote the numbers of vertices and edges in the edge decomposition graph, respectively, with boundary edges included in $m_{\mathrm{dec}}$. Each vertex therefore has $O(1)$ incident edges, including boundary edges, giving
\begin{equation}
    n_{\mathrm{dec}}=\nu_c,\qquad
    m_{\mathrm{dec}}=O(\nu_c).
    \label{eq:recovery-graph-size}
\end{equation}

The edge decomposition graph is constructed by looking up the original-DEM error mechanisms associated with each matched edge, rather than testing all pairs of matched edges. Using ordered indices, this takes $O(V\log(2+V))$ time and $O(V)$ memory.

Unlike the full $X$- and $Z$-graphs, recovery cannot connect distant selected edges through unmatched edges. When this restricted connectivity yields small connected components, recovery matching reduces to independent matching problems on these components and can be much faster than matching on the full $X$- and $Z$-graphs.

Let $s_j$ denote the number of vertices in the $j$th connected component of the edge decomposition graph after boundary edges are omitted. Then $\sum_j s_j=\nu_c$. Boundary edges impose no shared matching constraint between these components, so the components can be matched independently.

For a matching graph with $n$ vertices, $m$ edges, and $Q$ detection events, Sparse Blossom has the worst-case time bound~\cite{higgott2025sparse}
\begin{equation}
    T_{\mathrm{SB}}^{\mathrm{worst}}(n,m,Q)
    =O(nQ^3+mQ^2).
    \label{eq:sparse-blossom-worst}
\end{equation}

For component $j$, including its incident boundary edges, we have $n_j=s_j$, $m_j=O(s_j)$, and $Q_j\leq s_j$. Its worst-case matching time is therefore $O(s_j^4)$. Summing over components gives
\begin{equation}
\begin{aligned}
    T_{\mathrm{rec}}
    &=O\!\left(V\log(2+V)+\sum_j s_j^4\right),\\
    \sum_j s_j^4
    &\leq\left(\sum_j s_j\right)^4=\nu_c^4.
\end{aligned}
\label{eq:recovery-cost}
\end{equation}
The $O(V\log(2+V))$ term accounts for graph construction, scoring, and logical-class assignment. Since $\nu_c=O(V)$, recovery has an $O(V^4)$ worst-case time bound and uses $O(V)$ memory with sparse storage.

\subsection{Matching synthesis and SPC aggregation}

A recovered candidate $E$ and a class representative $F$ share the observed syndrome, so $\partial(E\oplus F)=0$. Traversing the detector incidences identifies the connected components of their $O(V)$-size symmetric difference in $O(V)$ time. Each component has zero detector boundary because distinct components share no detector. Logical labels and relative scores can be accumulated during the same traversal using a membership array for $F$.

Components with zero logical label are cycles. Let $b$ denote the number of components with nonzero logical labels. Within each group of equal logical label, components are sorted by their precomputed relative scores and paired in a single pass, with each component used at most once. Sorting and pairing therefore take $O(b\log(2+b))$ and $O(b)$ time, respectively~\cite{jones2024improved}. Within each comparison between a recovered candidate and a logical-class representative, the resulting cycles have disjoint sets of original-DEM error mechanism identifiers. Incremental representative and score updates, including maintenance of a fixed-capacity cycle heap, therefore take $O(V)$ time in total. Combining the $O(V)$ cost of component traversal and incremental updates with the $O(b\log(2+b))$ sorting cost and $O(b)$ pairing cost gives $T_{\mathrm{syn}}=O(V+b\log(2+b)+b)$. Each connected component contains at least one original-DEM error mechanism, so $b\leq |E\oplus F|\leq H=O(V)$. Therefore,
\begin{equation}
\begin{aligned}
    T_{\mathrm{syn}}
    &=O\!\left(V+b\log(2+b)\right)\\
    &=O\!\left(V\log(2+V)\right).
\end{aligned}
\label{eq:synthesis-cost}
\end{equation}
The component data, membership array, and cycle storage require $O(V)$ workspace.

SPC aggregation groups the retained cycles by overlap and evaluates the relative scores of the distinct XOR states generated within each group. With fixed cycle and enumeration budgets, the number of these states is bounded independently of $V$. Each state contains at most $O(V)$ original-DEM error mechanism identifiers. Constructing distinct states in a canonical ordered representation and evaluating their relative scores admits
\begin{equation}
    T_{\mathrm{SPC}}=O\!\left(V\log(2+V)\right),
    \qquad S_{\mathrm{SPC}}=O(V).
    \label{eq:spc-cost}
\end{equation}

At fixed candidate, logical-class, synthesis-pass, and SPC budgets, matching synthesis, SPC aggregation, and deduplication of recovered configurations together take $O(V\log(2+V))$ time and $O(V)$ memory. Including recovery therefore gives
\begin{equation}
\begin{aligned}
    T_{\mathrm{post}}(V)
    &=O\!\left(T_{\mathrm{rec}}(V)
              +V\log(2+V)\right),\\
    S_{\mathrm{post}}&=O(V).
\end{aligned}
\label{eq:postprocessing-cost}
\end{equation}

\subsection{Full-decoder time and memory}

Let $\mathcal{M}(V)$ bound the latency of each main
matching stage, including conditional reweighting and
the maximum runtime among its concurrent matching trials.
With fixed budgets and a fixed number of dependency
stages, even serial post-processing gives, for either
Diting or Libra,
\begin{equation}
\begin{aligned}
    T_{\mathrm{parallel}}
    &=O\!\left(\mathcal{M}(V)+T_{\mathrm{post}}(V)
               +V\log(2+V)\right)\\
    &=O\!\left(\mathcal{M}(V)+T_{\mathrm{rec}}(V)
               +V\log(2+V)\right),
\end{aligned}
\label{eq:full-decoder-models}
\end{equation}
where the first line includes parallel candidate collection, and the second follows from Eq.~\eqref{eq:postprocessing-cost}.
Since $n,m,Q=O(V)$,
Eq.~\eqref{eq:sparse-blossom-worst} gives
$\mathcal{M}^{\mathrm{worst}}=O(V^4)$.
Together with Eq.~\eqref{eq:recovery-cost}, this yields
the full-decoder worst-case bounds in
Eqs.~\eqref{eq:diting_worst_case}
and \eqref{eq:libra_worst_case}.

The empirical model describes expected per-shot time.
Sparse-Blossom benchmarks use $r=d$ and fit time per
cycle as $N_r^\alpha$, where $N_r=\Theta(d^2)$ and
$\alpha\simeq1.17\text{--}1.20$~\cite{higgott2025sparse}.
Along $r=\Theta(d)$, the corresponding cost model gives
\begin{equation}
\begin{aligned}
    \mathcal{M}^{\mathrm{model}}(V)
    &=O(rN_r^\alpha+V)=O(V^\eta),\\
    \eta&=\frac{1+2\alpha}{3}
          \simeq1.11\text{--}1.13.
\end{aligned}
\label{eq:cm-observed-volume}
\end{equation}
Applying this model to masked, reweighted, and
class-constrained matching trials, including the
maxima that determine stage latency, is an extrapolation
beyond those benchmarks.

For the recovery stage, we additionally assume
\begin{equation}
    T_{\mathrm{rec}}^{\mathrm{model}}(V)=O(V^\eta),
    \label{eq:recovery-cost-model}
\end{equation}
motivated by the restricted local connectivity of the
edge decomposition graph.
This assumption applies to recovery from all candidate
types considered here, including masked and
class-constrained candidates in Diting and ensemble
candidates in Libra.

At fixed budgets, Eq.~\eqref{eq:postprocessing-cost}
therefore gives
\begin{equation}
    T_{\mathrm{post}}^{\mathrm{model}}
    =O\!\left(V^\eta+V\log(2+V)\right)
    =O(V^\eta),
    \label{eq:postprocessing-model}
\end{equation}
since $\eta>1$.
Parallel candidate collection takes
$O(V\log(2+V))$ time and therefore also grows no faster
than the modeled main matching stages.
Substituting these costs into
Eq.~\eqref{eq:full-decoder-models} yields
Eqs.~\eqref{eq:diting_inferred_time}
and \eqref{eq:libra_inferred_time} under the stated
cost-model assumptions.

Let $P_{\mathrm D}$ be the maximum, over the decoding
schedule, of the combined number of active matching
tasks and stored trial results in Diting.
With sparse storage, each task or result uses $O(V)$
memory, while the fixed candidate pools and cycle heaps
also use $O(V)$. Thus, at fixed $R$,
\begin{equation}
    S_{\mathrm{Diting}}
    =O\!\left((1+P_{\mathrm D})V\right),
    \qquad S_{\mathrm{Libra}}=O(V).
    \label{eq:diting_space}
\end{equation}
Full masking-trial parallelism permits
$P_{\mathrm D}=O(V)$, giving an $O(V^2)$ peak-memory
bound. With concurrency capped at $P$, trials execute
in ordered batches. After each batch is collected,
only the retained candidates are kept and the remaining
trial outputs are released, giving
$S_{\mathrm{Diting}}(P)=O((1+P)V)$.
Fixed concurrency therefore gives $O(V)$ peak memory at the cost of increased per-shot decoding time.

\subsection{Tesseract comparison}

With $H=\Theta(V)$ error mechanisms, there are $2^H$
possible error subsets.
Consider an exhaustive-search model that examines each
subset once, with polynomial processing time and $O(V)$
storage per search node.
For a fixed number of search attempts, this gives the
conservative upper bounds
\begin{equation}
\begin{aligned}
    T_{\mathrm{Tess,uncapped}}
    &=O\!\left(2^H\operatorname{poly}(V)\right),\\
    S_{\mathrm{Tess,uncapped}}
    &=O(V2^H).
\end{aligned}
\end{equation}
These bounds describe the exhaustive-search model;
the runtime of Tesseract's heuristic A* search depends
on the nodes actually explored.
Tesseract limits the total number of nodes added to its
priority queue using the parameter
\texttt{pqlimit}~\cite{aghababaie2025tesseract}.
Let $Q_{\max}$ denote this limit, and let $J$ be the
number of sequential search attempts used for ensemble
reordering and/or beam climbing, with different detector
orderings and/or beam values.
If processing a search node, including generating its
successors and updating the priority queue, costs at most
$\Pi(V,Q_{\max})$, the resulting cost model is
\begin{equation}
\begin{aligned}
    T_{\mathrm{Tess,capped}}
    &=T_{\mathrm{init}}
       +O\!\left(JQ_{\max}\Pi(V,Q_{\max})\right),\\
    S_{\mathrm{Tess,capped}}
    &=O\!\left(S_{\mathrm{init}}+Q_{\max}V\right).
\end{aligned}
\end{equation}
Here $T_{\mathrm{init}}$ includes all initialization
performed for a shot and its search attempts, while
$S_{\mathrm{init}}$ includes resident data and
initialization memory. The memory bound allows $O(V)$
storage per search node, with search workspace reused
between attempts.
Fixed $J$ and $Q_{\max}$, together with polynomial
initialization and node-processing costs, give a
polynomial time model.
Reaching the \texttt{pqlimit} cutoff can produce a
``low-confidence'' outcome.

For Eq.~\eqref{eq:tesseract_fit_time}, we use the
surface-code results in Figs.~3(e) and 4(e) of
Ref.~\cite{grbic2026accelerating}, covering its short
beam and long beam configurations.
Each timing measurement uses
$N_{\mathrm{shot}}=1000$ decoding simulations.
Let $t_{\mathrm{before}}$ denote the total execution
time before optimization, and let $s_{\mathrm{red}}$
denote the percentage reduction in total execution
time after all four optimizations.
The mean decoding time per shot after optimization
is then
\begin{equation}
    \bar t_{\mathrm{opt}}
    =
    \frac{t_{\mathrm{before}}}{N_{\mathrm{shot}}}
    \left(1-\frac{s_{\mathrm{red}}}{100}\right).
\end{equation}
Over the tested distance range, we assume that
the mean decoding time can be approximated by
\begin{equation}
    \bar t_{\mathrm{opt}}\approx a_T d^\gamma,
\end{equation}
where $a_T$ is a fitted prefactor and $\gamma$
is the effective scaling exponent.
Taking logarithms gives
\begin{equation}
    \log\bar t_{\mathrm{opt}}
    \approx \log a_T+\gamma\log d.
\end{equation}
For each hardware architecture and physical error rate,
with the search configuration fixed as in
Ref.~\cite{grbic2026accelerating}, we perform a linear
least-squares fit of $\log\bar t_{\mathrm{opt}}$
against $\log d$ using the reported timings at
$d=7,9,11$.
The three hardware architectures and two physical
error rates give six configurations, yielding
$\gamma\simeq5.85\text{--}7.37$.
Along $r=\Theta(d)$, we have $V=\Theta(d^3)$, so the
corresponding exponent with respect to spacetime
volume is
\begin{equation}
    \beta=\frac{\gamma}{3}
    \simeq1.95\text{--}2.46.
\end{equation}

\bibliography{ref}

\end{document}